\documentclass[prd,preprintnumbers,amsmath,amssymb,nofootinbib,notitlepage]{revtex4-1}
\usepackage{graphicx,color}
\usepackage{subcaption}
\usepackage{bm}
\usepackage{multirow}
\usepackage{physics}
\makeatletter
\long\def\@makecaption#1#2{%
  \par
  \vskip\abovecaptionskip
  \begingroup
   \small\rmfamily
   \sbox\@tempboxa{\let\\\heading@cr \@make@capt@title{#1}{#2}}%
   \@ifdim{\wd\@tempboxa <\hsize}{%
     \global\@minipagefalse
     \hb@xt@\hsize{\hfil\unhbox\@tempboxa\hfil}%
   }{%
     \begingroup\samepage\flushing
      \let\footnote\@footnotemark@gobble
      \@make@capt@title{#1}{#2}\par
     \endgroup
   }%
  \endgroup
  \vskip\belowcaptionskip
}%
\makeatother
\usepackage[colorlinks=true,
urlcolor=blue,
linkcolor=blue,
citecolor=blue,
bookmarks=true,
bookmarksopen=true,
bookmarksnumbered=true]{hyperref}

\begin{document}

\title{A study of the $\Lambda_c\bar{N}$ system in a chiral quark model}

\author{Cheng-Rui Shu$^1$}\email{202212081@mail.sdu.edu.cn}
\author{Yan-Rui Liu$^1$}\email{yrliu@sdu.edu.cn}
\author{Fei Huang$^{2}$}\email{huangfei@ucas.ac.cn}

\affiliation{
   $^1$School of Physics, Shandong University, Jinan, Shandong 250100, China\\
   $^2$School of Nuclear Science and Technology, University of Chinese Academy of Sciences, Beijing 101408, China
}

\date{\today}

\begin{abstract}
We investigate the possible $S$-wave $\Lambda_c\bar{N}$ baryonium states in the framework of a chiral constituent quark model by solving the resonating group method (RGM) equation, where $\bar{N}$ denotes the antinucleon. Three models are considered, all of which include the one-gluon exchange, confinement, and scalar and pseudoscalar meson-exchange potentials; Models II and III additionally include the vector-meson exchange potential. Degenerate $^1S_0$ and $^3S_1$ bound states are found in all three models, with binding energies ranging from about $38$ to $145$ MeV. In contrast, no bound $\Lambda_cN$ states are found within our approach, in part because of the repulsive quark-exchange effect, which is present in the $\Lambda_cN$ system but absent in the $\Lambda_c\bar{N}$ system. The $\Lambda_c\bar{N}$ states resemble excited $D^{(*)}$ mesons and can be searched for at LHCb and Belle/Belle II.
\end{abstract}

\maketitle

\section{Introduction}\label{secI}

Since the discovery of the charmonium-like state $X(3872)$ by the Belle Collaboration in 2003~\cite{Belle:2003nnu}, a series of exotic mesons with hidden and open heavy quarks have been observed and identified as candidates for four-quark states~\cite{CDF:2009jgo, Belle:2004lle, BESIII:2020qkh, LHCb:2024smc, LHCb:2021auc, LHCb:2020bls, Belle:2011aa, LHCb:2020bwg, LHCb:2021vvq}. In addition to these tetraquark-like states, hidden-charm pentaquark-like baryons have also been detected in experiments~\cite{LHCb:2019kea, LHCb:2020jpq, LHCb:2021chn}. Their properties cannot be explained by the conventional hadron configurations, i.e. the $q\bar{q}$ mesons and $qqq$ baryons of the quark model. These discoveries have stimulated extensive theoretical investigations into the nature and internal structure of exotic hadrons. Various configurations have been proposed to describe these unconventional hadrons, including the compact multiquark picture, the hadron-hadron molecule picture, and the hybrid structure, etc. For recent reviews of experimental and theoretical progress in exotic hadrons, we refer the reader to Refs.~\cite{Briceno:2015rlt, Chen:2016qju, Guo:2017jvc, Karliner:2017qhf, Liu:2019zoy, Brambilla:2019esw, Chen:2022asf, Johnson:2024omq, Liu:2024uxn, Husken:2024rdk, Bai:2026atm, Wang:2025sic}. 

Unlike the abundant experimental discoveries of heavy-flavor tetraquark- and pentaquark-like states, the heavy-flavor hexaquark candidate has not been observed yet. The only confirmed dibaryon state is the well-known deuteron. Moreover, an $I(J^P)=0(3^+)$ $d^*(2380)$ dibaryon resonance below the $\Delta\Delta$ threshold was observed by the WASA-at-COSY Collaboration~\cite{Bashkanov:2008ih, WASA-at-COSY:2011bjg, WASA-at-COSY:2014dmv}. The concept of dibaryon states was first proposed by Dyson and Xuong~\cite{Dyson:1964xwa}. This topic attracted extensive attention after Jaffe's prediction of the H-dibaryon, which is composed of two $\Lambda$ baryons~\cite{Jaffe:1976yi}. After the observation of $X(3872)$, hexaquark states with one or more heavy quarks have been extensively studied in different approaches. Within the compact multiquark picture, various methods have been applied to study such states, e.g. the chromomagnetic interaction model~\cite{Liu:2021gva, Weng:2022ohh}, the constituent quark model~\cite{Vijande:2016nzk, Richard:2020zxb}, the flux tube model~\cite{G:2024zkc}, the MIT bag model~\cite{Zhang:2025dsx}, and the diffusion Monte Carlo technique~\cite{Alcaraz-Pelegrina:2022fsi}. Within the picture of hadronic molecules, methods such as the constituent quark model~\cite{Huang:2019esu, Du:2025pku}, the boson-exchange model~\cite{Chen:2013sba,Maeda:2015hxa, Meng:2017udf}, the lattice QCD simulation~\cite{Miyamoto:2017tjs, Miyamoto:2017ynx}, the QCD sum rule calculation~\cite{Chen:2016ymy, Wang:2019gal}, and the quark delocalization color screening model (QDCSM)~\cite{Huang:2013zva} were adopted. The G\"{u}rsey--Radicati mass formula has also been used to estimate the masses of such states~\cite{Beiming:2021bkj}.  

The interaction between a $\Lambda_c$ baryon and a nucleon has attracted a lot of attention because it is essential for determining whether the possible $\Lambda_cN$ dibaryon state or $\Lambda_c$ charmed hypernuclei can be formed. This issue has already been studied in Ref.~\cite{Dover:1977jw} within the framework of the one-boson-exchange (OBE) model. Dover and Kahana studied charmed hypernuclei and found that the $\Lambda_cN$ two-body bound states may not exist. In Refs.~\cite{Maeda:2015hxa, Liu:2011xc, Liu:2012zzo, Oka:2012wsv}, the OBE model was applied with the heavy quark symmetry and the channel-coupling effect. Possible bound states were predicted around the $\Lambda_cN$ threshold. This issue was also investigated in the QDCSM~\cite{Huang:2013zva}. An attractive interaction that is not strong enough to form bound states was found between the $\Lambda_c$ and the nucleon. The correlation functions were calculated in Refs.~\cite{Haidenbauer:2020kwo, Zheng:2026qtk} to study the $\Lambda_cN$ interactions. Ref.~\cite{Garcilazo:2019ryw} employed a constituent quark model to study the charmed baryon–nucleon interaction and found qualitative similarities with the OBE predictions. Unlike the OBE model, those quark-model calculations find no two-body bound states. The results of the lattice QCD simulations at unphysical points~\cite{Miyamoto:2017tjs, Miyamoto:2017ynx} and their extrapolations to the physical point~\cite{Haidenbauer:2017dua, Haidenbauer:2020uci} predicted an attractive interaction between the $\Lambda_c$ and the nucleon, which is weaker than the attraction obtained in the OBE model and cannot lead to two-body bound states. 
    
Though the dibaryon state $\Lambda_cN$ has been extensively studied theoretically, there is very little research on its baryon-antibaryon counterpart, the $\Lambda_c\bar{N}$ state with the same isospin $I=1/2$. On the experimental side, a significant enhancement near the $\Lambda_c\bar{p}$ threshold has been observed in the decay channels $B^-\to\Lambda_c^+\bar{p}\pi^-$, $\bar{B}^0\to\Lambda_c^+\bar{p}\pi^0$, and $B^-\to\Lambda_c^+\bar{p}K^-$ by the Belle~\cite{Belle:2004dmq}, BaBar~\cite{BaBar:2008get,BaBar:2010eti}, and LHCb~\cite{LHCb:2024jqy} Collaborations. Such an enhancement may possibly be attributed to a $\Lambda_c\bar{p}$ bound state. However, similar near-threshold enhancements have also been observed in other baryon-antibaryon systems. As alternative interpretations, these enhancements may arise from final-state interactions or the underlying dynamics of baryon-antibaryon production in meson decays. Further investigations are therefore needed to understand their origin. Here, we explore the bound-state problem in the $\Lambda_c\bar{N}$ system.

Studies of baryon-antibaryon systems, such as $N\bar{N}$ and $\Lambda_c\bar{\Lambda}_c$, have employed the G-parity transformation rule to relate their meson-exchange contributions to those in the corresponding baryon-baryon systems~\cite{Klempt:2002ap,Lee:2011rka,Chen:2017vai,Song:2022svi}. In particular, the $\pi$- and $\omega$-exchange contributions change sign under this transformation. The repulsive interactions in a baryon-baryon system may become attractive in the corresponding baryon-antibaryon system, potentially enhancing binding. For the $\Lambda_cN$ system, previous studies based on the OBE model have suggested the possible existence of bound states~\cite{Maeda:2015hxa,Liu:2011xc,Liu:2012zzo,Oka:2012wsv,Chen:2017vai}. If additional attraction exists, a more deeply bound $\Lambda_c\bar{N}$ baryonium state is more likely. Refs.~\cite{Meng:2017udf, Chen:2017vai} studied the $\Lambda_c\bar{N}$ system in the OBE framework. The authors found bound baryonium states with binding energies ranging from a few to tens of MeV, deeper than the $\Lambda_cN$ states. 

Chiral symmetry is the guiding principle in the light-quark sector, and the chiral SU(3) quark model is constructed to incorporate it. The quarks are coupled to the chiral fields through an interaction that preserves chiral symmetry; the spontaneous breaking of this symmetry accounts for the large effective masses of the constituent quarks, and its explicit breaking caused by the small current-quark masses generates the physical masses of the Goldstone bosons. Compared with a purely phenomenological constituent quark model, this model thus connects the quark-quark interaction to the symmetries of QCD, which makes it a reasonable framework for describing the non-perturbative QCD effects and the spectra and interactions in the light-flavor sector. This model has achieved success in describing the energies of baryon ground states, the nucleon-nucleon ($NN$) and nucleon-kaon ($KN$) scattering phase shifts, the hyperon-nucleon ($YN$) cross sections, the energy of the possible hexaquark state $d^*(2380)$, among others~\cite{Zhang:1994pp, Zhang:1997ny, Dai:2003dz, Huang:2004sj, Huang:2004ke, Huang:2005hy,Yuan:1999pg,Huang:2013nba,Huang:2015nja,Huang:2014kja,Lu:2017uey}. It has also been applied in the heavy-flavor sector~\cite{Wang:2011rga, Dong:2020nwk}. In this model~\cite{Zhang:1997ny}, the quark-quark interaction contains one-gluon-exchange (OGE) potential, phenomenological confinement potential, and the OBE potential from the exchanges of scalar and pseudoscalar mesons. For the extended version, an additional potential from vector meson exchange, which is regarded as a short-range interaction, is included, and the strength of the OGE interaction is thus largely reduced~\cite{Dai:2003dz}.

In this work, we apply this chiral SU(3) quark model and its extended version to study the $\Lambda_c\bar{N}$ bound-state problem by solving the resonating group method (RGM) equation~\cite{Wheeler:1937zza, Kamimura:1977okl,Oka:1981ri}, which is a well-established method for studying the interaction between two composite particles. The quark-quark (or quark-antiquark) interactions considered here can be classified into two types. One is between two light quarks ($qq$) and the other is between a heavy quark and a light quark ($Qq$), where $q=u,d,s$ and $Q=b,c$. The $qq$ interaction contains the OGE, confinement, and OBE potentials, while for the $Qq$ interaction we consider only the OGE and confinement potentials. The parameters of the $qq$ interaction are taken from previous studies, where they were fixed by fitting the energies of baryon ground states, the binding energy of the deuteron, the $NN$ scattering phase shifts, and the $YN$ scattering cross sections~\cite{Zhang:1997ny, Dai:2003dz, Huang:2004sj, Huang:2004ke}. For the $Qq$ interaction, the parameters are fixed from the energies of the ground states of the charmed hadrons. After the determination of the interaction parameters, we solve the RGM equation and discuss the bound-state problem. For comparison, we also study the energies of the $S$-wave $\Lambda_cN$ states.
    
This paper is organized as follows. In Sec.~\ref{secII}, we present the formalism, containing potentials from the chiral SU(3) quark model and the RGM equation for the bound-state problem. The values of the parameters and our calculation results for the $\Lambda_c\bar{N}$ system are shown in Sec.~\ref{secIII}. Next in Sec.~\ref{secIV}, we make a comparison between the results for $\Lambda_c\bar{N}$ and $\Lambda_cN$ within the same framework. Finally, a short discussion and summary are given in Sec.~\ref{secV}.

\section{Formalism}\label{secII}

\subsection{The chiral SU(3) quark model}\label{secII_1}

In the chiral SU(3) quark model, the interaction between light quarks consists of the OGE potential, the confinement potential, and the OBE potential from the exchanges of the scalar and pseudoscalar nonets; in the extended version, the vector nonet is included as well. When the model is generalized to the heavy-quark sector, the coupling between light mesons and heavy quarks is strongly suppressed. Thus, the quark-quark potential can be written as
\begin{equation}
V_{ij}=\left\{\begin{array}{lcl}
        V_{ij}^{\mathrm{OGE}}+V_{ij}^{\mathrm{conf}}+\sum_{M_a}V_{ij}^{M_a}, & \qquad &  ij=qq,\\[6pt]
        V_{ij}^{\mathrm{OGE}}+V_{ij}^{\mathrm{conf}}, & \qquad & ij=Qq, QQ.
        \end{array}\right.
\end{equation}
Here, $V_{ij}^{\mathrm{OGE}}$ is the OGE potential,
\begin{equation}
V_{ij}^{\mathrm{OGE}} = \frac{1}{4} g_i g_j \left(\bm{\lambda}_i^c\cdot\bm{\lambda}_j^c\right)\left[\frac{1}{r_{ij}}-\frac{\pi}{2}\left(\frac{1}{m_i^2}+\frac{1}{m_j^2}+\frac{4}{3}\frac{\bm{\sigma}_i\cdot\bm{\sigma}_j}{m_im_j}\right)\delta(\bm{r}_{ij})\right],
\end{equation}
where $g_i$ and $m_i$ are the OGE coupling parameter and the mass of the $i$-th constituent quark, respectively, and $r_{ij}$ is the distance between quarks $i$ and $j$. $\bm{\lambda}_i^c\cdot\bm{\lambda}_j^c$ and $\bm{\sigma}_i\cdot\bm{\sigma}_j$ respectively denote the color and spin operators. Only the central potentials are shown since we study the $S$-wave system in this work. The potentials below are handled in the same way. $V_{ij}^{\mathrm{conf}}$ is the confinement potential, which contributes to the non-perturbative QCD effect at long distances. We adopt the quadratic form in this work,
\begin{equation}
V_{ij}^{\mathrm{conf}} = -\left(\bm{\lambda}_i^c\cdot\bm{\lambda}_j^c\right) \left(a_{ij}^{c}\,r_{ij}^{2}+a_{ij}^{c0}\right),
\end{equation}
where $a_{ij}^c$ and $a_{ij}^{c0}$ are the strength and zero-point energy of the confinement potential, respectively. The OBE potential contains three parts,
\begin{equation}
V_{ij}^{M_a}=V_{ij}^{\sigma_a}+V_{ij}^{\pi_a}+V_{ij}^{\rho_a}.
\end{equation}
The three terms on the right-hand side correspond to the scalar-, pseudoscalar-, and vector-meson exchange potentials, respectively. In the chiral SU(3) quark model and its extended version, the Lagrangians describing the couplings between quarks and the scalar, pseudoscalar, and vector mesons are written as~\cite{Zhang:1997ny, Dai:2003dz},
\begin{align}
  \mathcal{L}_I^{\sigma_a} &=-g_{\mathrm{ch}}F(q^2)\bar{\psi}\lambda_a\sigma_a\psi,\\[6pt]
    \mathcal{L}_I^{\pi_a} &=-i\,g_{\mathrm{ch}}F(q^2)\bar{\psi}\gamma_5\lambda_a\pi_a\psi,\\[3pt]
   \mathcal{L}_I^{\rho_a} &=-g_{\mathrm{chv}}F(q^2)\bar{\psi}\left(\gamma_\mu\lambda_a\rho_a^\mu+\frac{f_{\mathrm{chv}}}{g_{\mathrm{chv}}}\frac{1}{2m_N}\sigma_{\mu\nu}\lambda_a\partial^\nu\rho_a^\mu\right)\psi,
\end{align}
where $\sigma_a$, $\pi_a$, and $\rho_a$ are scalar-, pseudoscalar-, and vector-meson fields, respectively. $g_{\mathrm{ch}}$ is the coupling constant for the scalar- and pseudoscalar-meson fields. $g_{\mathrm{chv}}$ and $f_{\mathrm{chv}}$ are the vector and tensor coupling constants for the vector-meson fields, respectively. $m_N$ is the nucleon mass. $F(q^2)=\sqrt{\Lambda^2/(\Lambda^2+q^2)}$ is the inserted form factor to describe the chiral field structure, where $\bm{q}$ is the three-momentum of the propagator and the cutoff mass $\Lambda$ is the chiral symmetry breaking scale. With these Lagrangians, we can obtain the quark-quark OBE potentials,
\begin{align}
   V_{ij}^{\sigma_a}&=-\frac{g_{\mathrm{ch}}^2}{4\pi}\frac{\Lambda^2}{\Lambda^2-m_{\sigma_a}^2} \frac{\lambda_i^a\lambda_j^a}{r} \left(e^{-m_{\sigma_a}r}-e^{-\Lambda r}\right),\\
   V_{ij}^{\pi_a}&=\frac{g_{\mathrm{ch}}^2}{48\pi}\frac{\Lambda^2}{\Lambda^2-m_{\pi_a}^2} \frac{\lambda_i^a\lambda_j^a}{r} \frac{\bm{\sigma}_i\cdot\bm{\sigma}_j}{m_im_j} \left(m_{\pi_a}^2e^{-m_{\pi_a}r}-\Lambda^2e^{-\Lambda r}\right),\\
   V_{ij}^{\rho_a}&=\frac{g_{\mathrm{chv}}^2}{4\pi}\frac{\Lambda^2}{\Lambda^2-m_{\rho_a}^2}\frac{\lambda_i^a\lambda_j^a}{r} \, \Bigg\{ \left(e^{-m_{\rho_a}r}-e^{-\Lambda r}\right)\nonumber\\
   & \quad +\frac{1}{6}\left[\frac{1}{m_im_j}+\frac{f_{\mathrm{chv}}}{g_{\mathrm{chv}}}\frac{1}{m_N}\left(\frac{1}{m_i}+\frac{1}{m_j}\right)+\left(\frac{f_{\mathrm{chv}}}{g_{\mathrm{chv}}}\right)^2\frac{1}{m_N^2}\right]\left(m_{\rho_a}^2e^{-m_{\rho_a}r}-\Lambda^2e^{-\Lambda r}\right)\bm{\sigma}_i\cdot\bm{\sigma}_j \, \Bigg\}.
\end{align}
Here, $m_{\sigma_a}$, $m_{\pi_a}$ and $m_{\rho_a}$ are the masses of the scalar, the pseudoscalar and the vector mesons, respectively.

The required quark-quark potentials are listed above, but for the $\Lambda_c\bar{N}$ system, the quark-antiquark potentials are also necessary. For the OGE and confinement potentials, $\bm{\lambda}_i^c\cdot\bm{\lambda}_j^c$ should be replaced with $-\bm{\lambda}_i^c\cdot\bm{\lambda}_j^{c*}$. For the OBE potential, $V_{i\bar{j}}^{M_a}=G_{M_a}V_{ij}^{M_a}$, where $G_{M_a}$ is the G-parity of meson $M_a$~\cite{Klempt:2002ap, Klempt:2005pp}. With these quark-quark and quark-antiquark potentials, we can obtain the total Hamiltonian written as
\begin{equation}
 H=\sum_iT_i-T_{\mathrm{CM}}+\sum_{i<j}V_{ij},
\end{equation}
where $T_i$ is the kinetic energy for the $i$-th quark and $T_{\mathrm{CM}}$ the center-of-mass kinetic energy. $V_{ij}$ contains quark-quark and quark-antiquark potentials.

\subsection{Resonating group method}\label{secII_2}
    
The $\Lambda_c\bar{N}$ system is a six-quark system, with three quarks (numbered 1, 2, 3) in cluster A and three antiquarks (numbered 4, 5, 6) in cluster B. We can construct the Jacobi coordinates to describe this system,
\begin{align}
 \bm{\xi}_1&=\bm{r}_2-\bm{r}_1, & \bm{\xi}_2&=\bm{r}_3-\frac{m_1\bm{r}_1+m_2\bm{r}_2}{m_1+m_2},\\[6pt]
 \bm{\xi}_3&=\bm{r}_5-\bm{r}_4, &  \bm{\xi}_4&=\bm{r}_6-\frac{m_4\bm{r}_4+m_5\bm{r}_5}{m_4+m_5},\\[6pt]
 \bm{R}&=\bm{R}_{\mathrm{A}}-\bm{R}_{\mathrm{B}}, &  \bm{R}_{\mathrm{CM}}&=\frac{m_{\mathrm{A}}\bm{R}_{\mathrm{A}}+m_{\mathrm{B}}\bm{R}_{\mathrm{B}}}{m_{\mathrm{A}}+m_{\mathrm{B}}},
\end{align}
where
\begin{align}
m_{\mathrm{A}}&=m_1+m_2+m_3, & m_{\mathrm{B}}&=m_4+m_5+m_6,\\[6pt]
\bm{R}_{\mathrm{A}}&=\frac{m_1\bm{r}_1+m_2\bm{r}_2+m_3\bm{r}_3}{m_{\mathrm{A}}}, & \bm{R}_{\mathrm{B}}&=\frac{m_4\bm{r}_4+m_5\bm{r}_5+m_6\bm{r}_6}{m_{\mathrm{B}}}.
\end{align}
Here, $\bm{r}_i$ is the coordinate of the $i$-th constituent quark; $\bm{\xi}_1,\bm{\xi}_2$ and $\bm{\xi}_3,\bm{\xi}_4$ are the internal Jacobi coordinates of clusters A and B, respectively; $\bm{R}$ is their relative coordinate; and $\bm{R}_{\mathrm{A}}$, $\bm{R}_{\mathrm{B}}$, and $\bm{R}_{\mathrm{CM}}$ are the center-of-mass coordinates of clusters A, B, and the two-cluster system, respectively. With these Jacobi coordinates, the RGM wavefunction of this six-quark system is written as
\begin{equation}\label{wavefunction}
\psi_{\mathrm{AB}} = \mathcal{A} \left\{\left[\chi_{\mathrm{A}}(\bm{\xi}_1,\bm{\xi}_2)\chi_{\mathrm{B}}(\bm{\xi}_3,\bm{\xi}_4)\chi(\bm{R})\chi_{\mathrm{CM}}(\bm{R}_{\mathrm{CM}})\right]\otimes\Phi_{\mathrm{A}}^{\mathrm{sfc}}\Phi_{\mathrm{B}}^{\mathrm{sfc}}\right\},
\end{equation}
where $\chi_{\mathrm{A}}$, $\chi_{\mathrm{B}}$, and $\chi_{\mathrm{CM}}$ are the spatial wavefunctions for the cluster A, the cluster B, and the center-of-mass motion of the six-quark system, respectively. $\chi(\bm{R})$ is the trial wavefunction of the relative motion of the two clusters, which can be obtained by solving the generalized eigenvalue equation shown later (Eq. \eqref{eigeneq}). $\Phi_{\mathrm{A}}^{\mathrm{sfc}}$ and $\Phi_{\mathrm{B}}^{\mathrm{sfc}}$ are the spin-flavor-color wavefunctions for the clusters A and B, respectively. $\mathcal{A}$ is the antisymmetrizing operator and it is necessary when identical fermions are present in different clusters. For the $\Lambda_c\bar{N}$ system, the operator $\mathcal{A}$ between clusters A and B has no effect, since cluster A contains quarks whereas cluster B contains antiquarks. In contrast, the antisymmetrization must be included for the $\Lambda_cN$ system because identical light quarks are present in both clusters, with the operator being $\mathcal{A}=1-\sum_{i\in A,j\in B}P_{ij}$, where $P_{ij}$ denotes the exchange of the $i$-th and $j$-th quarks. The RGM wavefunction~\eqref{wavefunction} satisfies the variational equation for a bound-state problem:
    \begin{equation}
        \bra{\delta\psi_{\mathrm{AB}}}H-E\ket{\psi_{\mathrm{AB}}}=0,
    \end{equation}
following which the RGM equation is obtained:
    \begin{equation}\label{RGMeq}
        \int\mathcal{L}(\bm{R}',\bm{R}'')\chi(\bm{R}'')\mathrm{d}\bm{R}''=0,
    \end{equation}
    with
    \begin{equation}
        \mathcal{L}(\bm{R}',\bm{R}'')=\mathcal{H}(\bm{R}',\bm{R}'')-E\mathcal{N}(\bm{R}',\bm{R}'').
    \end{equation}
The Hamiltonian kernel $\mathcal{H}(\bm{R}',\bm{R}'')$ and the normalization kernel $\mathcal{N}(\bm{R}',\bm{R}'')$ are expressed as
    \begin{align}
        \left\{\begin{array}{c}
            \mathcal{H}(\bm{R}',\bm{R}'')\\[6pt]
            \mathcal{N}(\bm{R}',\bm{R}'')
        \end{array}\right\}=
        &\bra{\chi_{\mathrm{A}}(\bm{\xi}_1,\bm{\xi}_2)\chi_{\mathrm{B}}(\bm{\xi}_3,\bm{\xi}_4)\chi_{\mathrm{CM}}(\bm{R}_{\mathrm{CM}})\delta(\bm{R}-\bm{R}')\otimes\Phi_{\mathrm{A}}^{\mathrm{sfc}}\Phi_{\mathrm{B}}^{\mathrm{sfc}}}\nonumber\\[6pt]
        &\left\{\begin{array}{c}H\\[6pt] 1\end{array}\right\}\ket{\mathcal{A} \left[\chi_{\mathrm{A}}(\bm{\xi}_1,\bm{\xi}_2)\chi_{\mathrm{B}}(\bm{\xi}_3,\bm{\xi}_4)\chi_{\mathrm{CM}}(\bm{R}_{\mathrm{CM}})\delta(\bm{R}-\bm{R}'')\otimes\Phi_{\mathrm{A}}^{\mathrm{sfc}}\Phi_{\mathrm{B}}^{\mathrm{sfc}}\right]}.
    \end{align}
To simplify the coordinate-space integration, we assume a Gaussian spatial wavefunction for each constituent quark,
    \begin{equation}\label{quarkfunc}
        \phi(\bm{r}_i)=\left(\frac{m_i\omega}{\pi}\right)^{3/4}\exp\left[-\frac{m_i\omega}{2}\bm{r}_i^2\right],
    \end{equation}
where $\omega=1/(m_ib_i^2)$ is the harmonic-oscillator parameter, taken to be the same for all quarks, and $b_i$ is the corresponding harmonic-oscillator width for quark $i$. The spatial wavefunctions $\chi_{\mathrm{A}}$, $\chi_{\mathrm{B}}$, and $\chi_{\mathrm{CM}}$ are written as
\begin{align}
        \chi_{\mathrm{A}}(\bm{\xi}_1, \bm{\xi}_2)&=\left(\frac{m_{\xi_1}\omega}{\pi}\right)^{3/4}\left(\frac{m_{\xi_2}\omega}{\pi}\right)^{3/4}\exp\left[-\frac{m_{\xi_1}\omega}{2}\bm{\xi}_1^2\right]\exp\left[-\frac{m_{\xi_2}\omega}{2}\bm{\xi}_2^2\right],\\[6pt]
        \chi_{\mathrm{B}}(\bm{\xi}_3,\bm{\xi}_4)&=\left(\frac{m_{\xi_3}\omega}{\pi}\right)^{3/4}\left(\frac{m_{\xi_4}\omega}{\pi}\right)^{3/4}\exp\left[-\frac{m_{\xi_3}\omega}{2}\bm{\xi}_3^2\right]\exp\left[-\frac{m_{\xi_4}\omega}{2}\bm{\xi}_4^2\right],\\[6pt]
        \chi_{\mathrm{CM}}(\bm{R}_{\mathrm{CM}})&=\left(\left(m_{\mathrm{A}}+m_{\mathrm{B}}\right)\frac{\omega}{\pi}\right)^{3/4}\exp\left[-\frac{\omega}{2}\left(m_{\mathrm{A}}+m_{\mathrm{B}}\right)\bm{R}_{\mathrm{CM}}^2\right],
\end{align}
with
\begin{align}
 m_{\xi_1}&=\frac{m_1m_2}{m_1+m_2}, & m_{\xi_2}&=\frac{(m_1+m_2)m_3}{m_{\mathrm{A}}},\\[6pt]
 m_{\xi_3}&=\frac{m_4m_5}{m_4+m_5}, & m_{\xi_4}&=\frac{(m_4+m_5)m_6}{m_{\mathrm{B}}}.
\end{align}
To solve the RGM equation~\eqref{RGMeq}, we adopt the generator coordinate method (GCM) and expand $\chi(\bm{R})$ in a basis of Gaussian functions $\chi(\bm{R},\bm{S}_i)$ centered at $\bm{S}_i$,
\begin{equation}\label{basefunc}
    \chi(\bm{R},\bm{S}_i)=\left(\frac{\omega\mu_{\mathrm{AB}}}{\pi}\right)^{3/4}\exp\left[-\frac{1}{2}\omega\mu_{\mathrm{AB}}\left(\bm{R}-\bm{S}_i\right)^2\right],
\end{equation}
where $\mu_{\mathrm{AB}}=m_{\mathrm{A}}m_{\mathrm{B}}/(m_{\mathrm{A}}+m_{\mathrm{B}})$ and $\bm{S}_i$ is the generator coordinate. $\chi(\bm{R})$ can be obtained from the partial-wave projection of $\chi(\bm{R},\bm{S}_i)$,
\begin{equation}
	\chi(\bm{R})=\sum_ic_i\int\chi(\bm{R},\bm{S}_i)Y_{LM}(\hat{\bm{S}}_i)\mathrm{d}\hat{\bm{S}}_i,
\end{equation}
where $c_i$ is the coefficient to be determined. The partial-wave expansion of the trial wavefunction $\chi(\bm{R})$ is
\begin{equation}
    \chi(\bm{R})=\sum_L\frac{1}{R}\chi_L(R)Y_{LM}(\hat{\bm{R}}),
\end{equation}
in which
\begin{equation}
	\chi_L(R)=\sum_{i=1}^Nc_iu_L(R,S_i).
\end{equation}
Then we can obtain
\begin{align}
   u_L(R,S_i)&=R\int\chi(\bm{R},\bm{S}_i)Y_{LM}(\hat{\bm{S}}_i)Y_{LM}^*(\hat{\bm{R}})\mathrm{d}\hat{\bm{S}}_i\mathrm{d}\hat{\bm{R}}\nonumber\\
    &=4\pi R\left(\frac{\omega\mu_{\mathrm{AB}}}{\pi}\right)^{3/4}\exp\left[-\frac{1}{2}\omega\mu_{\mathrm{AB}}\left(R^2+S_i^2\right)\right]i_L(\omega\mu_{\mathrm{AB}}RS_i),
\end{align}
where $i_L$ is the $L$-th modified spherical Bessel function. We introduce the single-quark Gaussian spatial wavefunction centered at the generator coordinate $\bm{S}_i$,
\begin{equation}
 \phi(\bm{r}_i,\bm{S}_i)=\left(\frac{m_i\omega}{\pi}\right)^{3/4}\exp\left[-\frac{m_i\omega}{2}\left(\bm{r}_i-\bm{S}_i\right)^2\right].
\end{equation}
Then the spatial part of the RGM wavefunction~\eqref{wavefunction} expanded in terms of the basis functions shown in Eq.~\eqref{basefunc} can be written in the quark coordinates,
\begin{align}
 \phi_{\mathrm{AB}}^{\mathrm{sp}}(\bm{r}_{1\text{--}6},\bm{S}_i)&=\chi_{\mathrm{A}}(\bm{\xi}_1,\bm{\xi}_2)\chi_{\mathrm{B}}(\bm{\xi}_3,\bm{\xi}_4)\chi(\bm{R},\bm{S}_i)\chi_{\mathrm{CM}}(\bm{R}_{\mathrm{CM}})\nonumber\\
        &=\prod_{j=1}^3\phi\left(\bm{r}_j,\frac{\mu_{\mathrm{AB}}}{m_{\mathrm{A}}}\bm{S}_i\right)\prod_{k=4}^6\phi\left(\bm{r}_k,-\frac{\mu_{\mathrm{AB}}}{m_{\mathrm{B}}}\bm{S}_i\right).
\end{align}
This treatment simplifies the spatial integration. The generalized eigenvalue equation for the bound-state problem of the $L$-th partial wave state is obtained from the RGM equation~\eqref{RGMeq},
\begin{equation}\label{eigeneq}
  \sum_{j=1}^N \left(\mathcal{H}_{ij}^L-E\mathcal{N}_{ij}^L\right) c_j=0,   \qquad (i=1,\dots,N),
\end{equation}
where the kernel elements $\mathcal{H}_{ij}^L$ and $\mathcal{N}_{ij}^L$ are
\begin{equation}\label{kernel}
\left\{\begin{array}{c}
   \mathcal{H}_{ij}^L\\[6pt] \mathcal{N}_{ij}^L
    \end{array}\right\}
    =\int\phi_{\mathrm{AB}}^{\mathrm{sp}}(\bm{r}_{1\text{--}6},\bm{S}_i)
    \left\{\begin{array}{c} H\\[6pt] 1 \end{array}\right\}
    \mathcal{A} \left[\phi_{\mathrm{AB}}^{\mathrm{sp}}(\bm{r}_{1\text{--}6},\bm{S}_j)\right] Y_{LM}^*(\hat{\bm{S}}_i)Y_{LM}(\hat{\bm{S}}_j)\prod_{k=1}^6\mathrm{d}\bm{r}_k\mathrm{d}\hat{\bm{S}}_i\mathrm{d}\hat{\bm{S}}_j.
\end{equation}
It should be noted that, for brevity, we have omitted the spin, flavor, and color parts of the wavefunction in the derivation of the generalized eigenvalue equation~\eqref{eigeneq} and of the kernel elements~\eqref{kernel}. However, they should be taken into account in practical calculations.

\section{Numerical Results}\label{secIII}

Before solving the bound-state problem of $\Lambda_c\bar{N}$, we determine the parameters in the formulae shown above. The input parameters are the quark mass $m_{n}=313$ MeV ($n=u,d$) and the corresponding harmonic-oscillator width $b_n$ which is taken as $0.5$ fm in the chiral SU(3) quark model and $0.45$ fm in its extended version. For the charm quark mass $m_c$, we take three typical values, $m_c=1430$ MeV~\cite{Zhang:2006hv}, $1550$ MeV~\cite{Vijande:2004at}, and $1870$ MeV~\cite{Silvestre-Brac:1993zem}, to test the dependence of our results on $m_c$.
    
The meson masses occurring in the OBE potentials are taken from the PDG~\cite{ParticleDataGroup:2026mpi}, except for the isoscalar singlet $\sigma$, whose mass is obtained by fitting the binding energy of the deuteron. The isovector state $\sigma'$ and the isoscalar octet state $\epsilon$ are both assigned $980$ MeV, and for $\sigma$ three values of $m_\sigma$ are considered, corresponding to three models that differ in how the vector mesons are treated. Because the vector-meson exchange also acts at short range, the strength of the OGE interaction is reduced accordingly, so that $g_n$ also differs among the three models (Table~\ref{tableI}). In Model I, the coupling between the quark field and the vector meson field is not considered, meaning $g_{\mathrm{chv}}=f_{\mathrm{chv}}=0$, with $m_\sigma$ being $595$ MeV. In Models II and III, the vector meson coupling is considered and we take $(g_{\mathrm{chv}},f_{\mathrm{chv}}/g_{\mathrm{chv}})=(2.351,0)$ and $(1.973,2/3)$, respectively. The values of $m_\sigma$ in these two models are set to $535$ MeV and $547$ MeV, respectively. The coupling constant for the scalar and pseudoscalar meson fields, $g_{\mathrm{ch}}$, is determined from the relation
\begin{equation}
    \frac{g_{\mathrm{ch}}^2}{4\pi}=\frac{g_{NN\pi}^2}{4\pi} \frac{9}{25} \frac{m_n^2}{m_N^2},
\end{equation}
with $g_{NN\pi}^2/4\pi=13.67$ taken from experiments. The cutoff mass $\Lambda$ is taken to be $1100$ MeV, close to the chiral symmetry breaking scale~\cite{Obukhovsky:1990tx, Henley:1990kw, Kusainov:1991vn, Buchmann:1991cy}.

The mixing between $\eta_1$ and $\eta_8$ is taken into account using the empirical mixing angle $\theta_{\eta}=-23^\circ$. The $\sigma$ and $\epsilon$ mesons are taken as pure SU(3) singlet and octet states, i.e., their mixing angle is set to $0^\circ$. 
The vector mesons $\omega$ and $\phi$ are assumed to be ideally mixed, corresponding to a mixing angle of $-54.7^\circ$ with the quark components $(u\bar{u}+d\bar{d})/\sqrt{2}$ and $s\bar{s}$, respectively.  

The light-quark parameters, namely the OGE coupling constant $g_n$, the confinement strength $a_{nn}$, and the corresponding zero-point energy $a_{nn}^0$, are adopted from previous works~\cite{Huang:2005cj,Huang:2005jf,Huang:2005gw}. These parameter sets have successfully reproduced the ground-state baryon masses, the deuteron binding energy, the $NN$ scattering phase shifts, and the $YN$ cross sections. The charm-quark OGE coupling constant $g_c$ and the charm–light confinement parameters $a_{cn}$ and $a_{cn}^0$ are determined using the masses of $\Lambda_c$ and $\Sigma_c$, together with the stability condition for $\Lambda_c$. Specifically, $g_c$ is fixed by reproducing the mass difference $m_{\Sigma_c}-m_{\Lambda_c}$. With $g_c$ fixed, $a_{cn}$ is determined from the condition $\partial m_{\Lambda_c}/\partial\omega=0$. Finally, $a_{cn}^0$ is adjusted to reproduce the mass sum $m_{\Lambda_c}+m_{\Sigma_c}$. We collect the resulting parameter values in Table~\ref{tableI}.

\begin{table}[htbp]
\caption{Model parameters. The couplings $g_n$ and $g_c$ are dimensionless, and the units of the confinement strengths and of their zero-point energies are given in the header. The light-quark mass $m_n=313$ MeV ($n=u,d$), $g_{\mathrm{ch}}^2/4\pi=0.55$, and $\Lambda=1100$ MeV are common to all the parameter sets.}\label{tableI}
\centering
\setlength{\tabcolsep}{5pt}
\begin{tabular}{c c c c c c c c}
\hline
Model & $m_c$ (MeV) & $g_n$ & $g_c$ & $a_{nn}$ & $a_{cn}$ & $a_{nn}^0$ & $a_{cn}^0$ \\
 & & & & (fm$^{-3}$) & (fm$^{-3}$) & (fm$^{-1}$) & (fm$^{-1}$) \\
\hline
I   & 1430 & 0.88 & 0.31 & 0.24 & 0.73 & $-0.22$ & $-0.40$ \\
    & 1550 & 0.88 & 0.33 & 0.24 & 0.75 & $-0.22$ & $-0.51$ \\
    & 1870 & 0.88 & 0.38 & 0.24 & 0.77 & $-0.22$ & $-0.80$ \\
\hline
II  & 1430 & 0.24 & 0.85 & 0.23 & 1.29 & $-0.37$ & $-0.68$ \\
    & 1550 & 0.24 & 0.90 & 0.23 & 1.31 & $-0.37$ & $-0.80$ \\
    & 1870 & 0.24 & 1.04 & 0.23 & 1.36 & $-0.37$ & $-1.09$ \\
\hline
III & 1430 & 0.36 & 0.55 & 0.20 & 1.27 & $-0.32$ & $-0.68$ \\
    & 1550 & 0.36 & 0.59 & 0.20 & 1.29 & $-0.32$ & $-0.79$ \\
    & 1870 & 0.36 & 0.68 & 0.20 & 1.34 & $-0.32$ & $-1.09$ \\
\hline
\end{tabular}
\end{table}

\begin{figure*}[tbp]
\centering
\begin{minipage}[c]{0.98\textwidth}\centering
	\begin{subfigure}{0.32\linewidth}\centering
		\includegraphics[width=\linewidth]{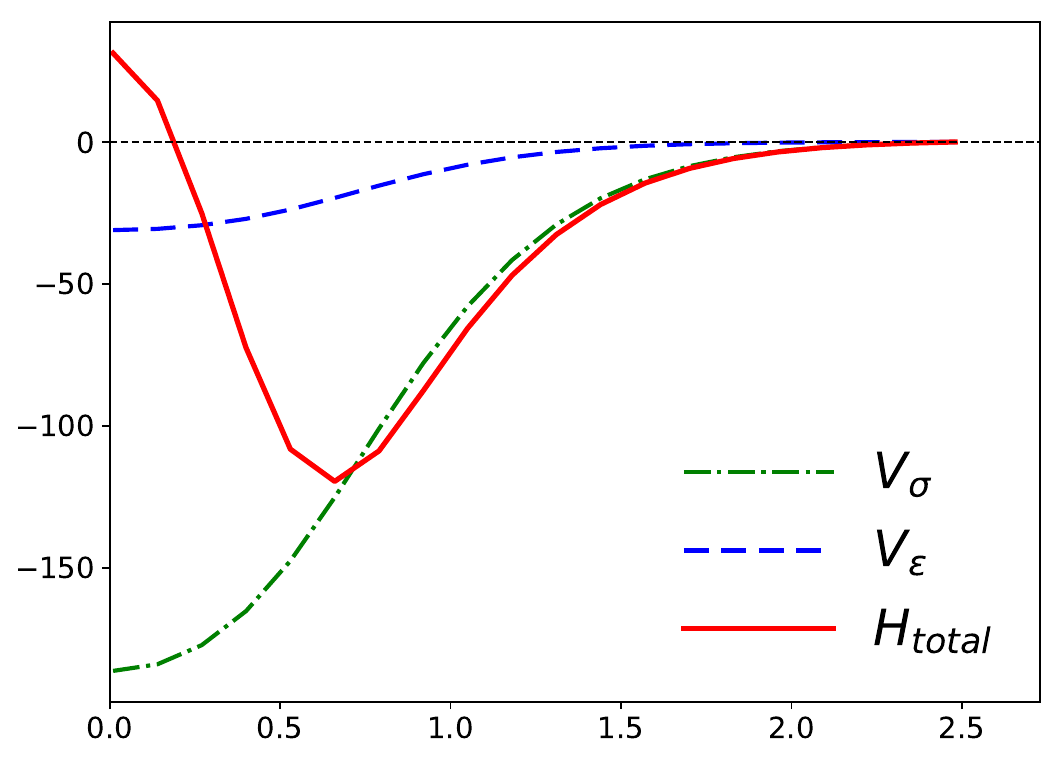}
		\caption{Model I, $m_c=1430$~MeV}
	\end{subfigure}%
	\hfill
	\begin{subfigure}{0.32\linewidth}\centering
		\includegraphics[width=\linewidth]{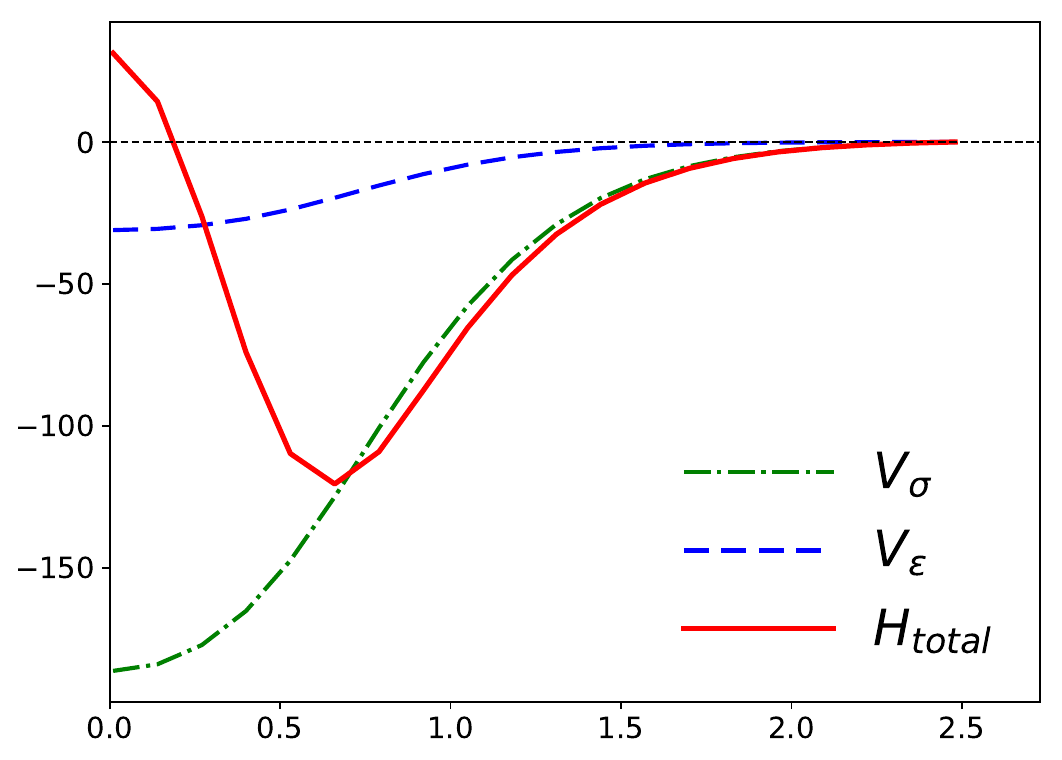}
		\caption{Model I, $m_c=1550$~MeV}
	\end{subfigure}%
	\hfill
	\begin{subfigure}{0.32\linewidth}\centering
		\includegraphics[width=\linewidth]{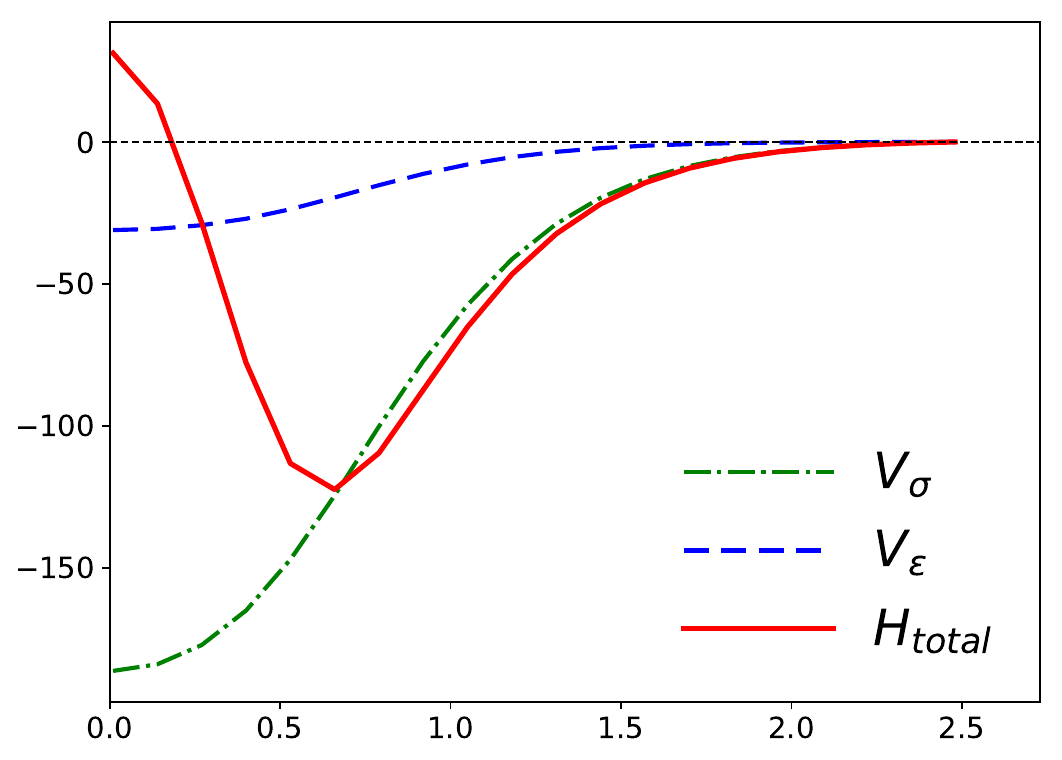}
		\caption{Model I, $m_c=1870$~MeV}
	\end{subfigure}
	\par\vspace{0.4em}
	\begin{subfigure}{0.32\linewidth}\centering
		\includegraphics[width=\linewidth]{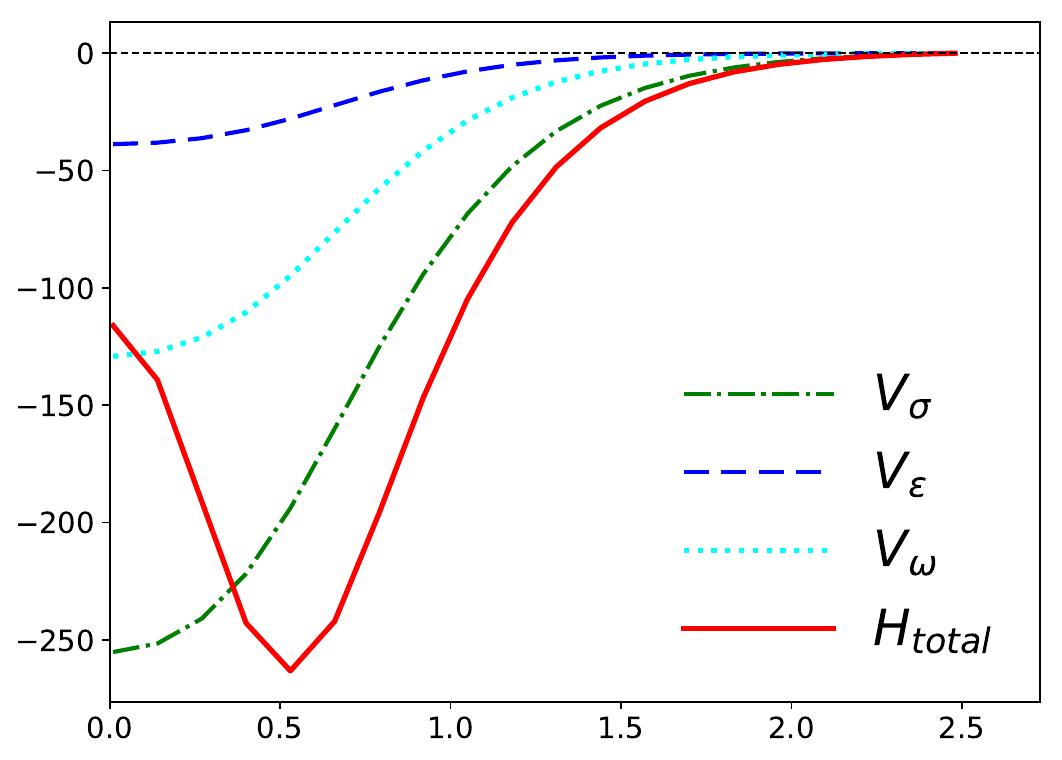}
		\caption{Model II, $m_c=1430$~MeV}
	\end{subfigure}%
	\hfill
	\begin{subfigure}{0.32\linewidth}\centering
		\includegraphics[width=\linewidth]{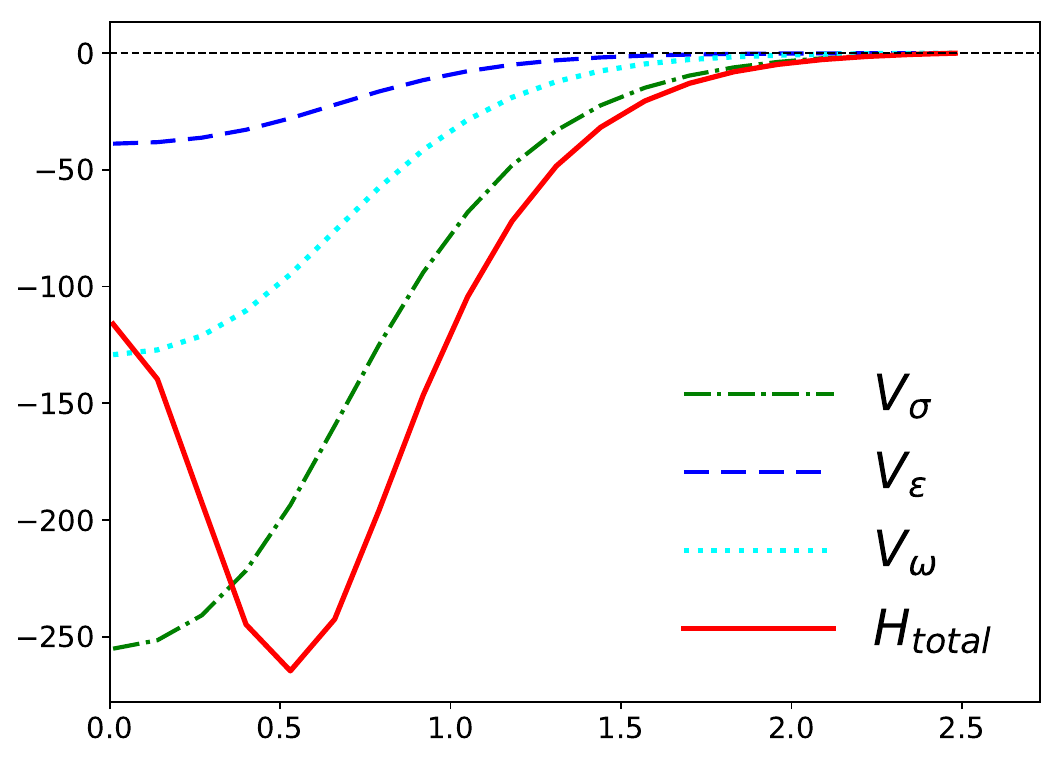}
		\caption{Model II, $m_c=1550$~MeV}
	\end{subfigure}%
	\hfill
	\begin{subfigure}{0.32\linewidth}\centering
		\includegraphics[width=\linewidth]{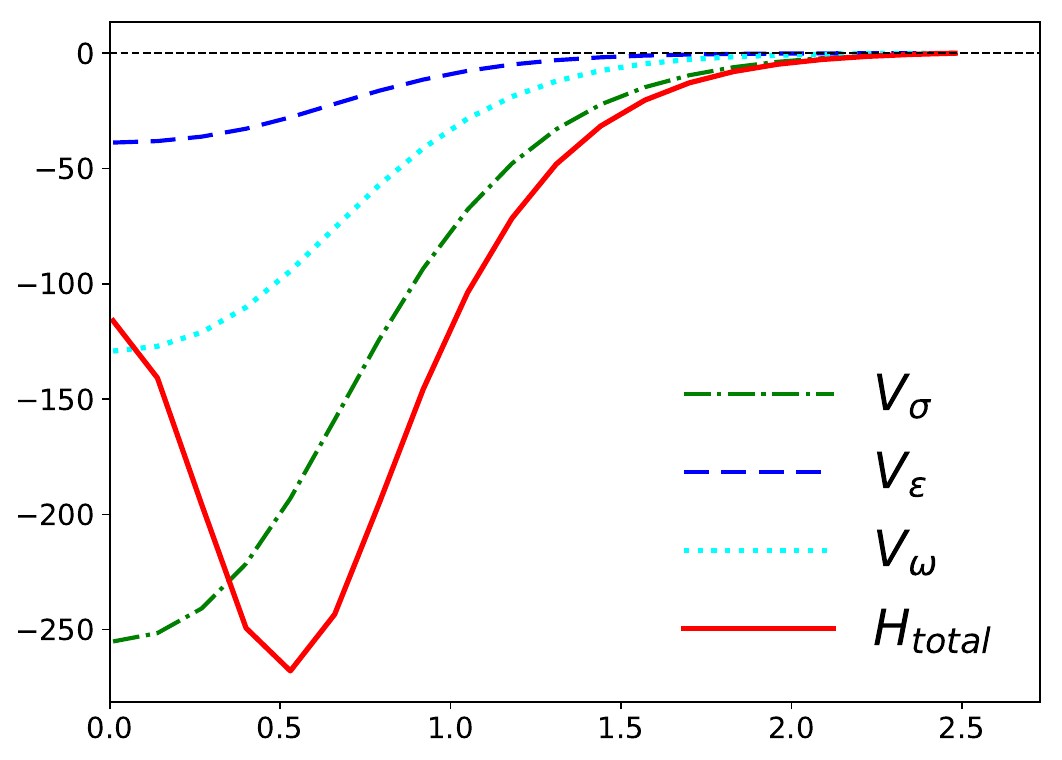}
		\caption{Model II, $m_c=1870$~MeV}
	\end{subfigure}
	\par\vspace{0.4em}
	\begin{subfigure}{0.32\linewidth}\centering
		\includegraphics[width=\linewidth]{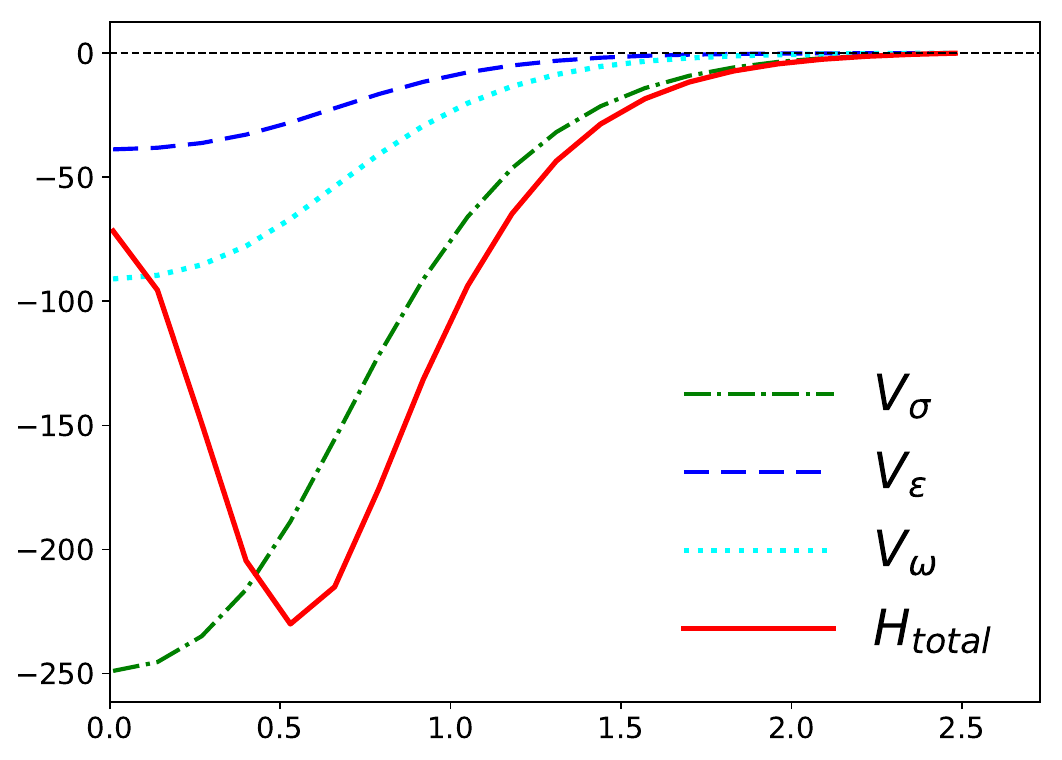}
		\caption{Model III, $m_c=1430$~MeV}
	\end{subfigure}%
	\hfill
	\begin{subfigure}{0.32\linewidth}\centering
		\includegraphics[width=\linewidth]{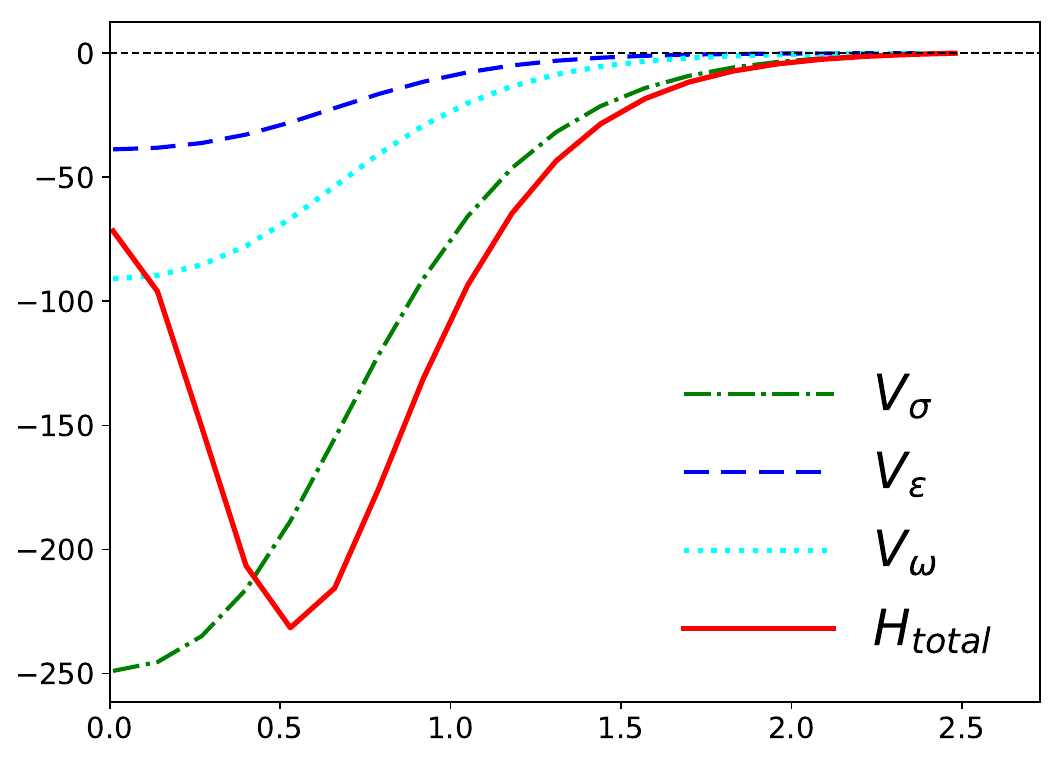}
		\caption{Model III, $m_c=1550$~MeV}
	\end{subfigure}%
	\hfill
	\begin{subfigure}{0.32\linewidth}\centering
		\includegraphics[width=\linewidth]{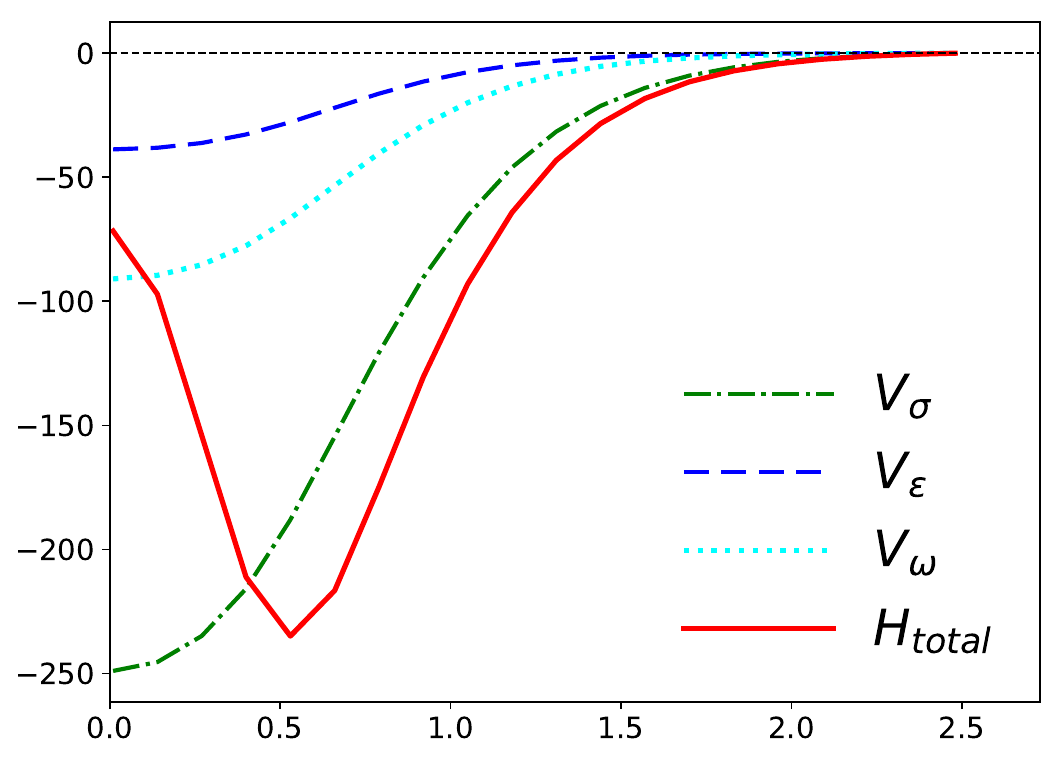}
		\caption{Model III, $m_c=1870$~MeV}
	\end{subfigure}
\end{minipage}
\captionsetup{justification=raggedright,singlelinecheck=false}
\caption{Normalized diagonal GCM matrix elements of the potentials $V_{\sigma}$, $V_{\epsilon}$, and $V_{\omega}$, and of the total Hamiltonian $H_{\mathrm{total}}$ for the $\Lambda_c\bar{N}$ system. In each plot, the horizontal and vertical axes represent the magnitude of the generator coordinate $S_i$ in units of fm and the corresponding matrix element in units of MeV, respectively. The $\omega$-exchange contribution is included only in Models II and III.}\label{figure1}
\end{figure*}

With the fixed parameters, we first calculate the normalized diagonal GCM matrix elements $\mathcal{H}_{ii}^0/\mathcal{N}_{ii}^0$ for the $S$-wave $\Lambda_c\bar{N}$ system to examine the effective interaction between the two clusters. We show the effective interaction as a function of the magnitude of the generator coordinate, $S_i=|\bm{S}_i|$, in Fig.~\ref{figure1}. The curves are the same for both the spin-singlet $^1S_0$ channel and the spin-triplet $^3S_1$ channel. The interaction between $\Lambda_c$ and $\bar{N}$ is strongly attractive in all three models, suggesting the possibility of bound $\Lambda_c\bar{N}$ states. The nonvanishing meson-exchange contributions arise from the $\sigma$ and $\epsilon$ meson exchanges, together with the $\omega$ meson exchange in the extended models. In the absence of the quark-exchange effect between the two clusters, the OGE and confinement contributions cancel after summing over all intercluster quark-antiquark pairs, because both clusters are color singlets. The $\sigma'$- and $\rho$-exchange contributions vanish because $\Lambda_c$ is an isoscalar and does not couple to isovector mesons. The pseudoscalar-meson-exchange contributions also vanish, since the light diquark in $\Lambda_c$ carries spin zero and the spin-dependent pseudoscalar coupling therefore has a vanishing matrix element. Our results show that the effective Hamiltonian between the two clusters is only weakly sensitive to the chosen charm-quark mass $m_c$. Compared with Model I, Models II and III yield a more attractive $\sigma$-exchange potential and include an additional attractive $\omega$-exchange contribution, suggesting stronger binding in these two models. Moreover, the $\omega$-exchange contribution is more attractive in Model II than in Model III. One expects a stronger binding in Model II.

An attractive interaction does not always result in a binding solution. We solve the generalized eigenvalue equation~\eqref{eigeneq} to determine whether the $\Lambda_c\bar{N}$ system supports a bound state. We do find binding solutions and the results are listed in Table~\ref{tableII}. Our calculations yield identical eigenvalues for the $^1S_0$ and $^3S_1$ states, which is consistent with the effective Hamiltonian results presented above. The $S$-wave $\Lambda_c\bar{N}$ states are deeply bound in all three models for all adopted values of $m_c$. The binding energies range from $37.9$ to $145.2$ MeV, and the choice of $m_c$ has little impact. The shallowest and the deepest bound states are obtained in Models I and II, respectively, which is consistent with the above discussion of the effective Hamiltonian. The $^1S_0$ and $^3S_1$ states carry $J^P=0^-$ and $1^-$, respectively.

Since the parameters are fixed by reproducing the masses of $\Lambda_c$ and $\Sigma_c$, the absolute mass of a bound state is given by $M=m_{\Lambda_c}+m_N-B$. Taking $m_{\Lambda_c}=2286.5$ MeV and $m_N=938.9$ MeV, the threshold is $m_{\Lambda_c}+m_N=3225.4$ MeV, and the predicted $\Lambda_c\bar{N}$ states lie between $3080$ and $3188$ MeV.

Finally, we note that the annihilation of a quark-antiquark pair into gluons or light mesons is not included in our potential. Annihilation requires a strong overlap of the quark wavefunctions of the two clusters and is therefore a very short-range process, usually described in the quark model by a contact interaction proportional to $\delta(\bm{r})$ in the relative coordinate~\cite{Huang:2003we}. Since the binding energies found above for the $\Lambda_c\bar{N}$ states are in the range of $38$ to $145$ MeV, the two clusters are not driven to very small separations, where such a contact interaction would be most effective. We therefore expect the annihilation channel to give a limited correction to the binding energies obtained here, without changing the conclusion that the $\Lambda_c\bar{N}$ system is bound. A quantitative estimate would require an explicit treatment of the annihilation kernel together with the corresponding intermediate meson states, which is beyond the scope of the present work.

\begin{table}[htbp]
		\caption{The binding energy (B.E.) of $\Lambda_c\bar{N}$ states in Models I, II, and III in units of MeV.}\label{tableII}
	\centering
	\setlength{\tabcolsep}{5pt}
	\begin{tabular}{cccc}
		\hline
		$m_c$ (MeV) & B.E. (I) & B.E. (II) & B.E. (III) \\
		\hline
		1430 & 37.9 & 140.2 & 111.7 \\
		1550 & 38.8 & 141.8 & 113.2 \\
		1870 & 40.8 & 145.2 & 116.4 \\
		\hline
	\end{tabular}
\end{table}
    
\section{Comparison with the $\Lambda_cN$ case}\label{secIV}

In previous works within the OBE framework~\cite{Meng:2017udf,Chen:2017vai}, only $\sigma$ and $\omega$ meson exchanges were included for the $\Lambda_cN$ and $\Lambda_c\bar{N}$ systems. The $\Lambda_c\bar{N}$ states were predicted to be more deeply bound than the $\Lambda_cN$ counterparts, because the $\omega$ exchange is attractive for $\Lambda_c\bar{N}$ but repulsive for $\Lambda_cN$. In the present quark model framework, we can also compare results for the two systems. In this framework, besides the $\omega$-exchange contribution, the quark-exchange effect between the \textit{cnn} and \textit{nnn} clusters may also give rise to significant repulsion for the $\Lambda_cN$ states. Therefore, in this work, the $\Lambda_cN$ states are likely to be more weakly bound than the $\Lambda_c\bar{N}$ states, or even unbound. To reach a conclusion, we calculate the energies of the $\Lambda_cN$ states in the $^1S_0$ and $^3S_1$ channels.

\begin{figure*}[tbp]
\centering
	\begin{minipage}[c]{0.98\textwidth}
		\centering
		\begin{subfigure}{0.32\linewidth}
			\centering
			\includegraphics[width=\linewidth]{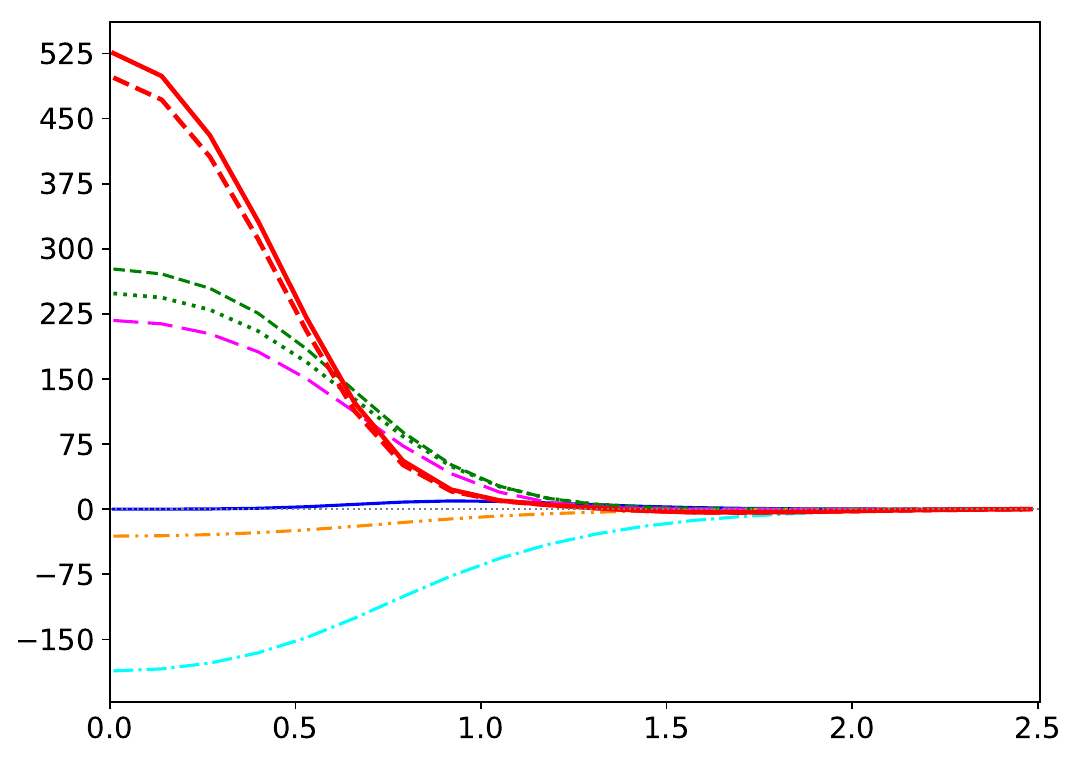}
			\caption{Model I, $m_c=1430$~MeV}
		\end{subfigure}%
		\hfill
		\begin{subfigure}{0.32\linewidth}
			\centering
			\includegraphics[width=\linewidth]{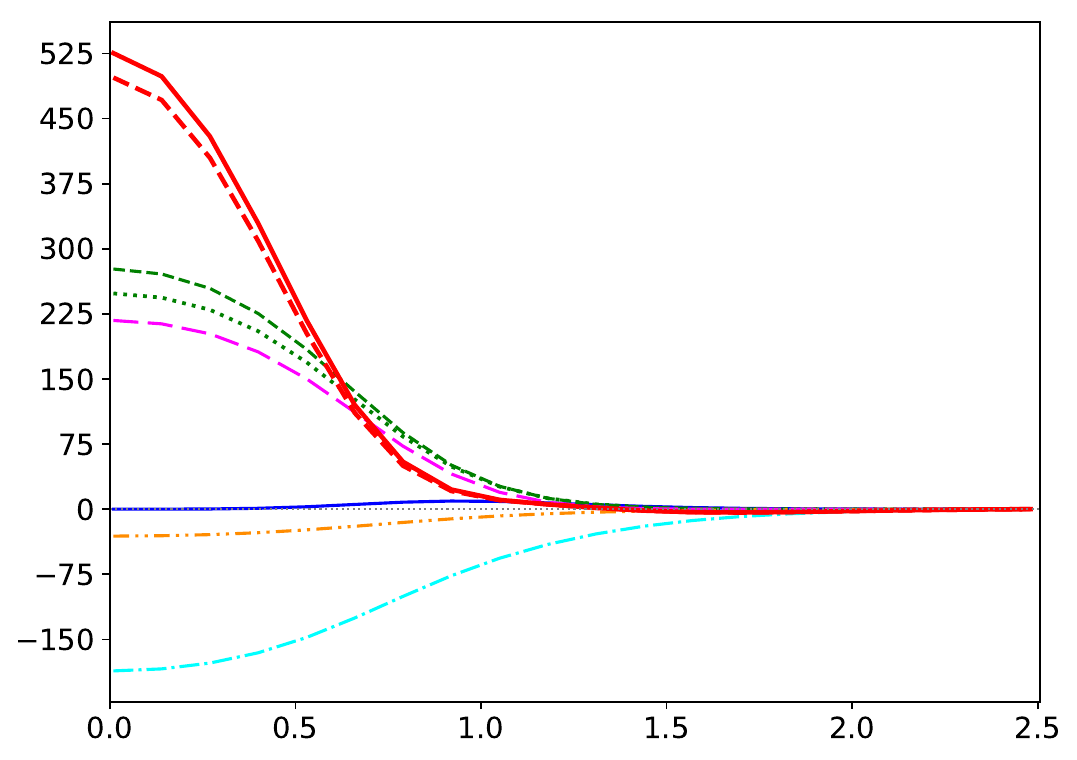}
			\caption{Model I, $m_c=1550$~MeV}
		\end{subfigure}%
		\hfill
		\begin{subfigure}{0.32\linewidth}
			\centering
			\includegraphics[width=\linewidth]{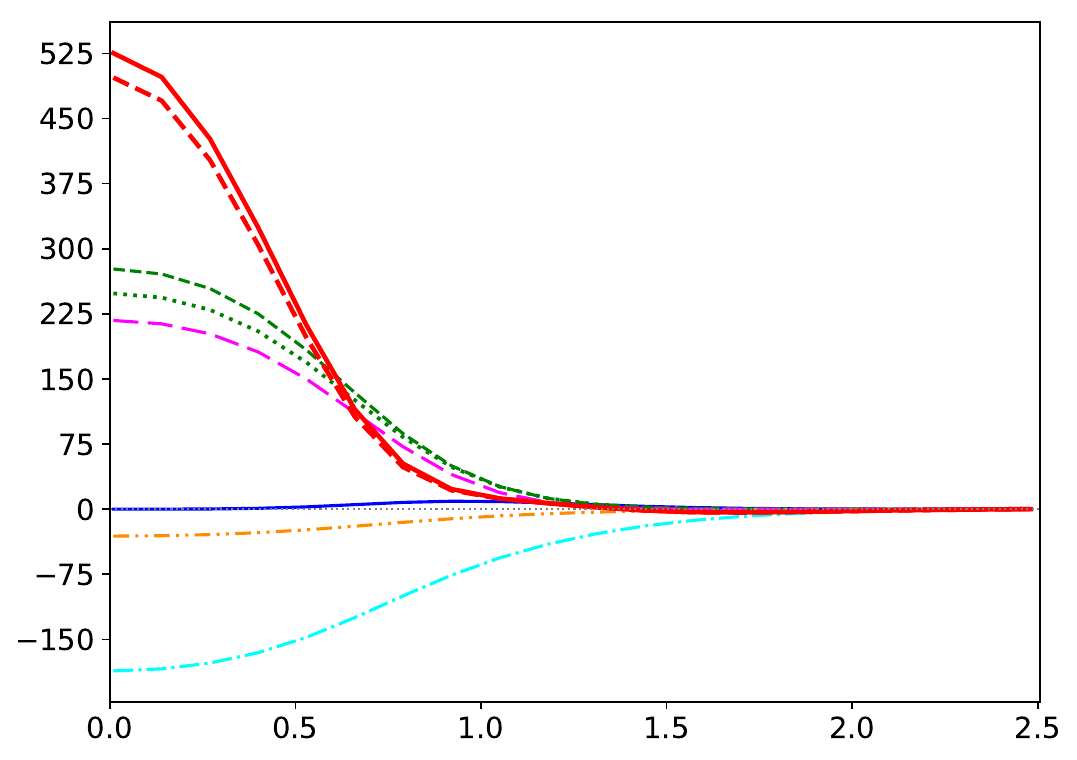}
			\caption{Model I, $m_c=1870$~MeV}
		\end{subfigure}
		\par\vspace{0.4em}
		\begin{subfigure}{0.32\linewidth}
			\centering
			\includegraphics[width=\linewidth]{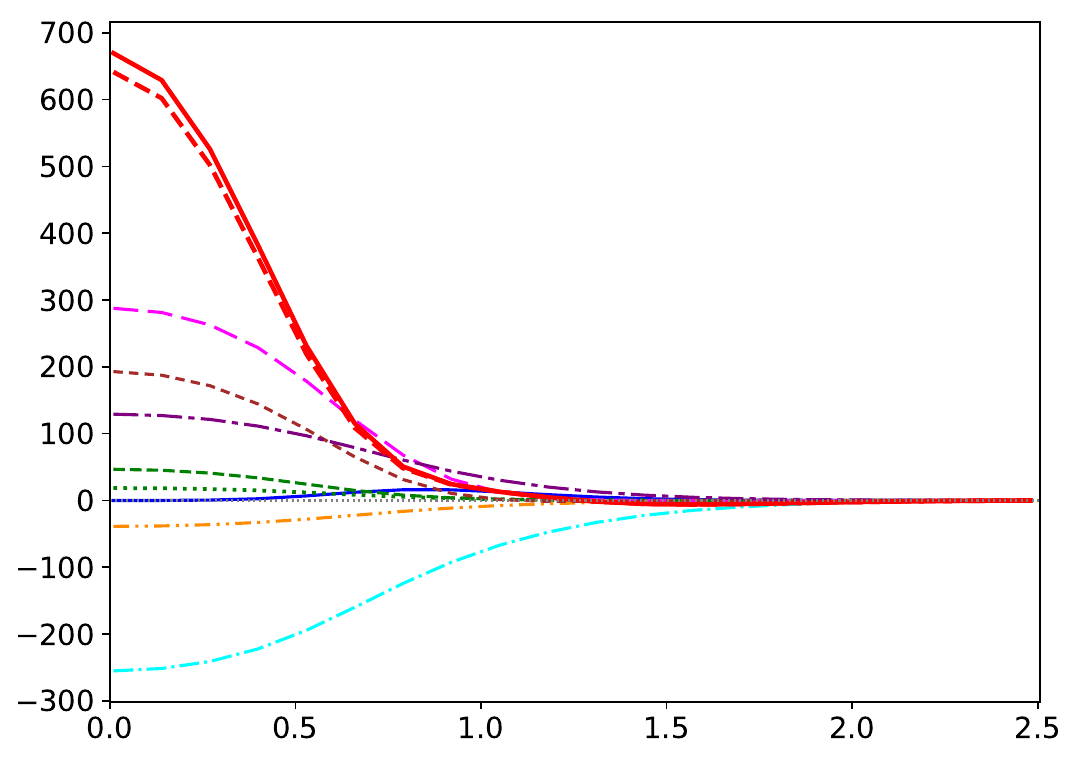}
			\caption{Model II, $m_c=1430$~MeV}
		\end{subfigure}%
		\hfill
		\begin{subfigure}{0.32\linewidth}
			\centering
			\includegraphics[width=\linewidth]{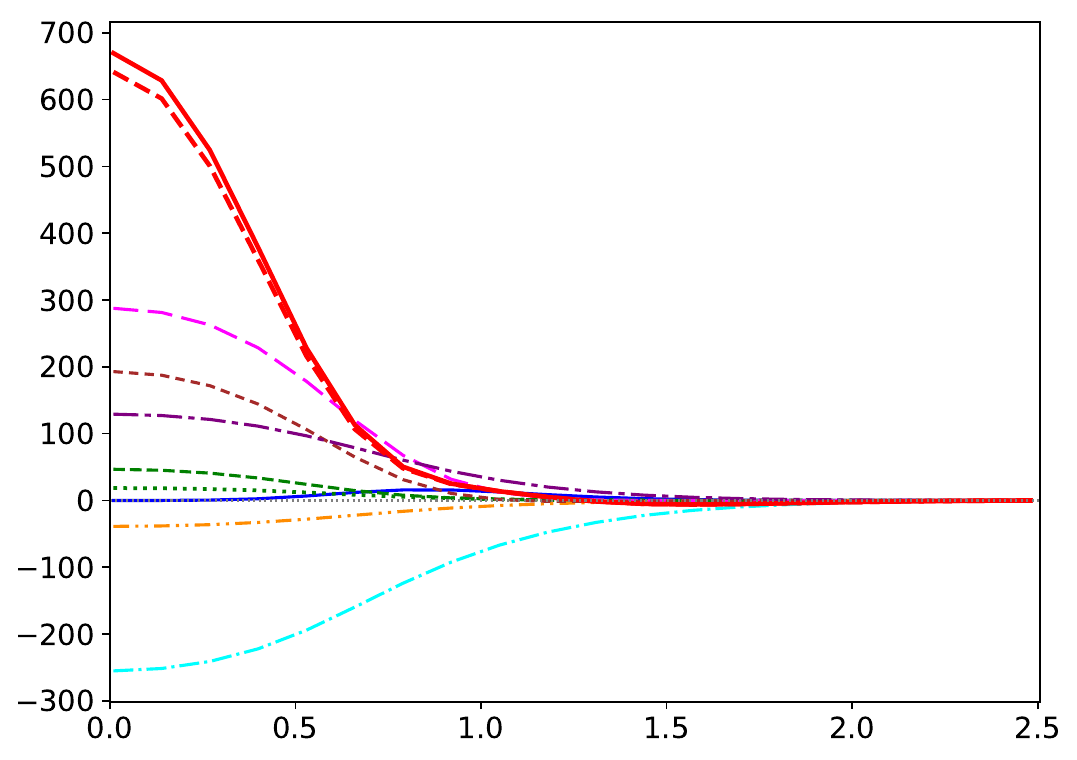}
			\caption{Model II, $m_c=1550$~MeV}
		\end{subfigure}%
		\hfill
		\begin{subfigure}{0.32\linewidth}
			\centering
			\includegraphics[width=\linewidth]{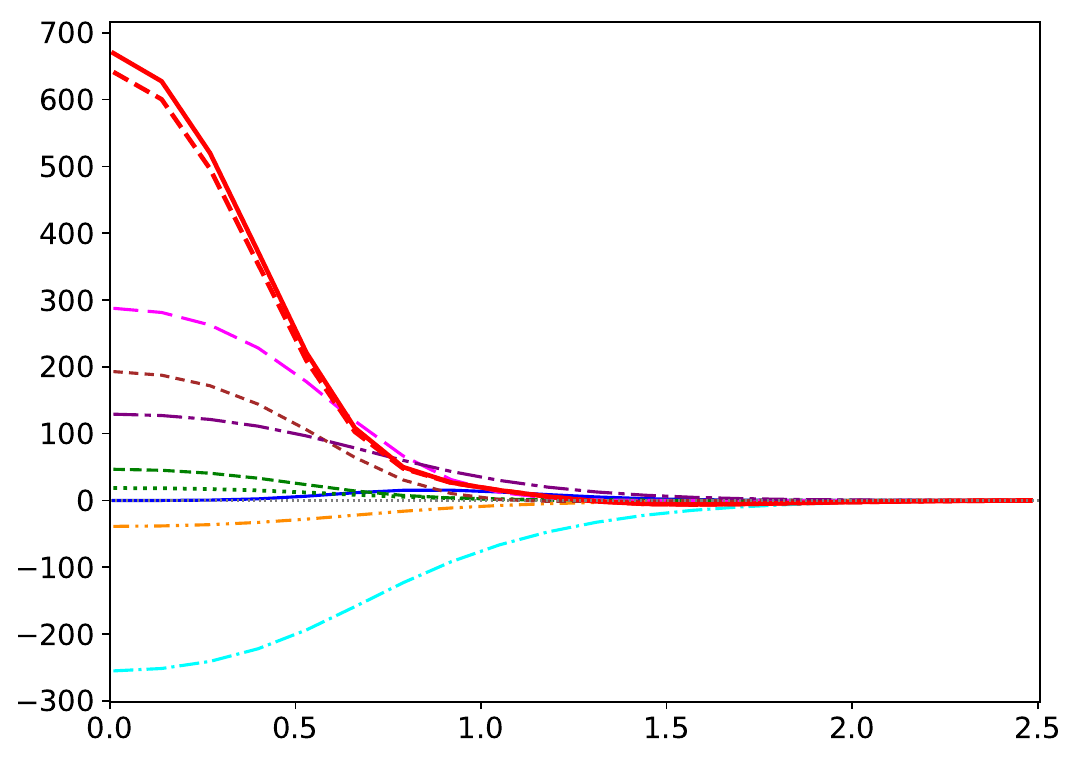}
			\caption{Model II, $m_c=1870$~MeV}
		\end{subfigure}
		\par\vspace{0.4em}
		\begin{subfigure}{0.32\linewidth}
			\centering
			\includegraphics[width=\linewidth]{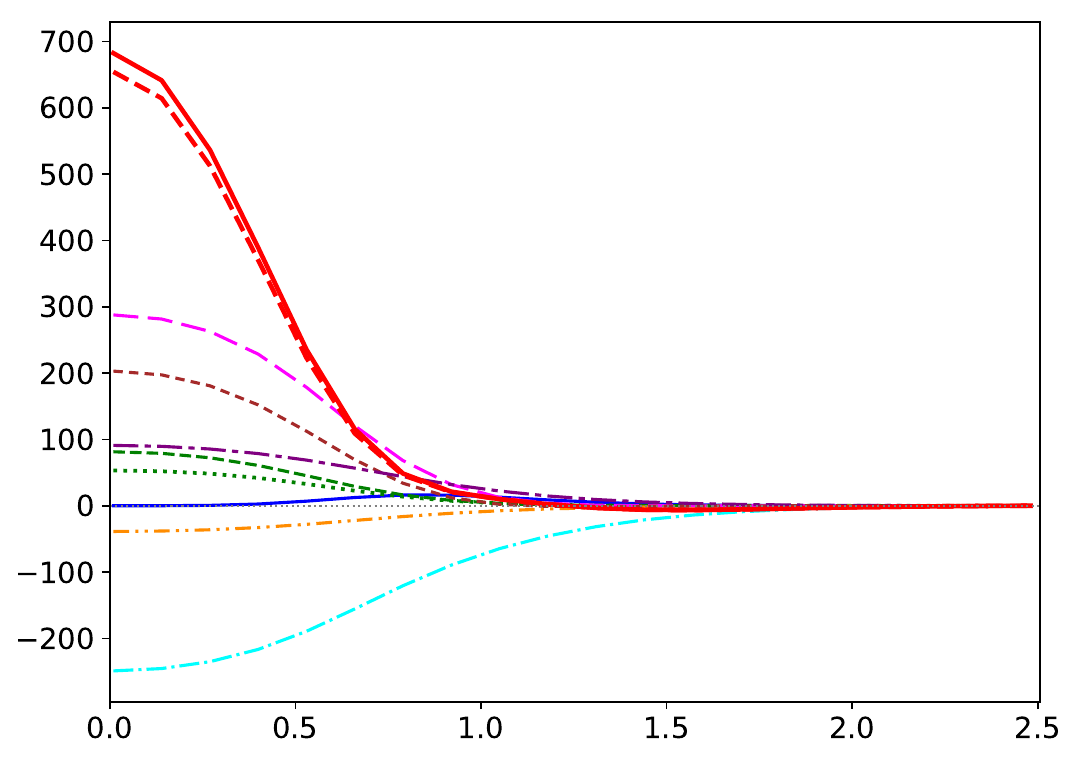}
			\caption{Model III, $m_c=1430$~MeV}
		\end{subfigure}%
		\hfill
		\begin{subfigure}{0.32\linewidth}
			\centering
			\includegraphics[width=\linewidth]{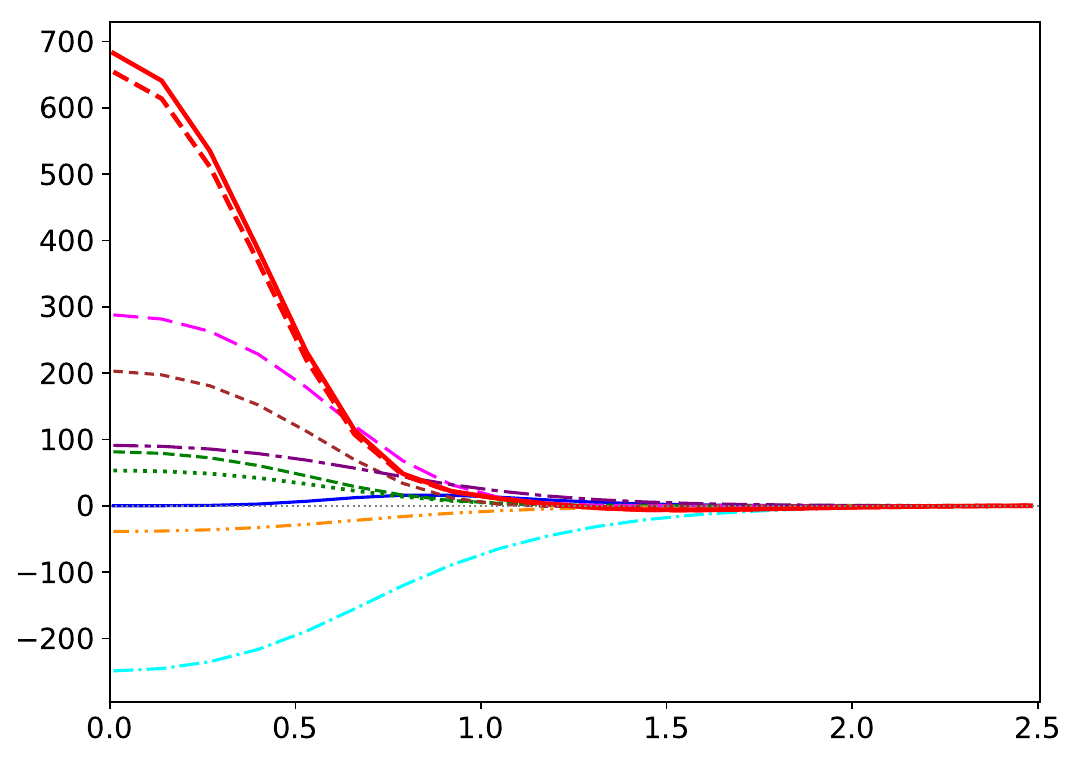}
			\caption{Model III, $m_c=1550$~MeV}
		\end{subfigure}%
		\hfill
		\begin{subfigure}{0.32\linewidth}
			\centering
			\includegraphics[width=\linewidth]{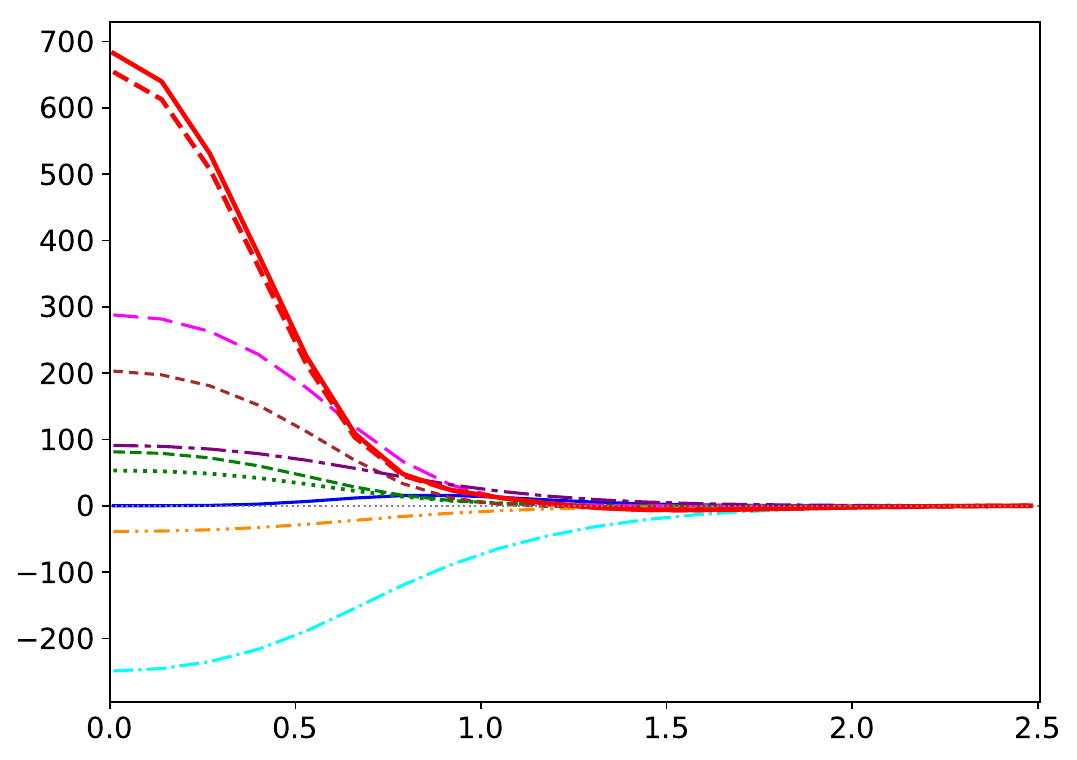}
			\caption{Model III, $m_c=1870$~MeV}
		\end{subfigure}
	\end{minipage}
	\includegraphics[width=0.96\textwidth]{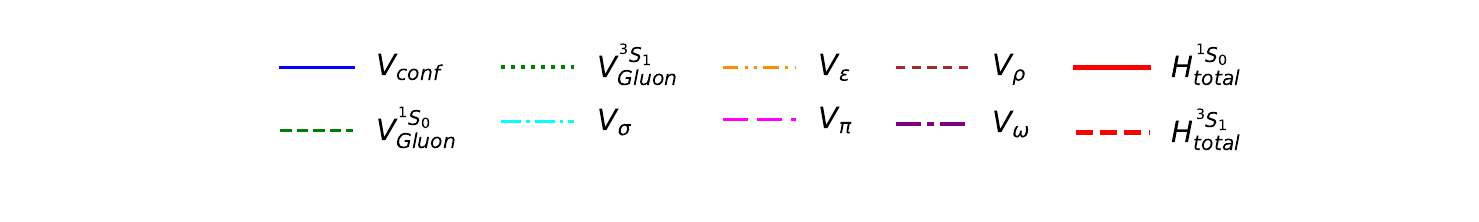}
	\par\vspace{-1em}
		\captionsetup{justification=raggedright,singlelinecheck=false}
	\caption{Normalized diagonal GCM matrix elements of the OGE, the confinement, and the OBE potentials, and of the total Hamiltonian $H_{\mathrm{total}}$ for the $\Lambda_cN$ system. In each plot, the horizontal and vertical axes represent the magnitude of the generator coordinate $S_i$ in units of fm and the corresponding matrix element in units of MeV, respectively. The diagonal matrix elements of the OGE potential and the total Hamiltonian differ between the $^1S_0$ and $^3S_1$ states, as indicated by the superscripts. The diagonal matrix elements of the $\sigma'$-, $\eta$-, and $\eta'$-exchange potentials are not shown because they are only a few MeV in magnitude.}\label{figure2}
\end{figure*}

The normalized diagonal GCM matrix elements for the $\Lambda_cN$ states are shown in Fig.~\ref{figure2}, both for the individual potential contributions and for the total Hamiltonian. In our calculation, the confinement potential, the OGE potential, and the $\pi$- and $\rho$-exchange potentials are repulsive because of the short-range quark-exchange term arising from the antisymmetrization operator $\mathcal{A}$ between $\Lambda_c$ and $N$. Such quark-exchange contributions vanish in the $\Lambda_c\bar{N}$ system. In addition, the $\omega$-exchange contribution is repulsive in the $\Lambda_cN$ system but attractive in the $\Lambda_c\bar{N}$ system, as related by the G-parity transformation. Within our single-channel calculation, all potential contributions except the OGE one are identical in the $^1S_0$ and $^3S_1$ $\Lambda_cN$ channels. This equality reflects the decoupling of the charm-quark spin in these contributions: the light degrees of freedom in $\Lambda_c$ carry zero total spin, and the exchanged mesons couple only to light quarks in our model. The equality of the corresponding matrix elements can be demonstrated using spin-recoupling relations involving Wigner $6j$ symbols. The two channels would be degenerate in the absence of interactions involving the charm-quark spin. The color-magnetic interaction from OGE breaks this degeneracy, producing a small splitting between the two states, as shown in Fig.~\ref{figure2}. Solving the generalized eigenvalue equation~\eqref{eigeneq} for the $\Lambda_cN$ system, we obtain nearly identical energies for the $^1S_0$ and $^3S_1$ states, with a difference of about $10^{-2}$ MeV, consistent with the small splitting discussed above. However, neither state is bound in all the three models.

To see how important the short-range quark-exchange effect is in the bound-state problem, we neglect the antisymmetrization between quarks in different clusters and recalculate the binding energies. For Model I with $m_c=1550$ MeV we obtain a binding energy of $38.8$ MeV for the $\Lambda_cN$ state. This is exactly the value found for the $\Lambda_c\bar{N}$ state in the same model. In Model I the vector-meson exchange is switched off, so that without the antisymmetrization the two systems are described by the same Hamiltonian. This agreement provides a self-consistency check of the two calculations. In Models II and III, the binding energies become $12.9$ and $22.3$ MeV, respectively. They are smaller than the corresponding $\Lambda_c\bar{N}$ values, $141.8$ and $113.2$ MeV. Clearly, the quark-exchange effect plays an important role in the $\Lambda_cN$ bound-state problem.


Channel coupling is not included in the present calculation, although it has been shown to be essential for binding in previous hadron-level molecule studies~\cite{Liu:2012zzo,Liu:2011xc,Maeda:2015hxa}. The current calculation cannot determine whether the inclusion of such an effect at the quark level would lead to binding solutions. Therefore, we tentatively conclude that the $\Lambda_c N$ states are unbound in the present single-channel calculation. Similar to our results, the QDCSM study found no bound $\Lambda_cN$ state, even with channel coupling included~\cite{Huang:2013zva}. If a $\Lambda_c N$ bound state is established in a more complete treatment, it would be stable under the strong interaction, while the $\Lambda_c\bar{N}$ state would decay into a charmed meson accompanied by light mesons, such as $D\pi\pi$ and $D^*\pi\pi$.

\section{Discussion and summary}\label{secV}

The bound-state problem of $\Lambda_c\bar{N}$ has already been studied in Refs.~\cite{Meng:2017udf, Chen:2017vai} in the hadron-level OBE model, where the $\Lambda_c$ and the $\bar{N}$ are treated as pointlike hadrons. In both works the interaction consists of $\sigma$ and $\omega$ exchange, with $m_\sigma=600$~MeV taken as an input and the couplings estimated from the quark model, and a cutoff is introduced at each vertex and varied over a phenomenological range. Since the $\sigma$-exchange potential scales as $g_\sigma^2/m_\sigma^2$ at low momentum transfer, the binding depth is governed by these two inputs rather than by the dynamics of the system: the binding energies obtained are $3.1$--$56.5$ MeV in Ref.~\cite{Meng:2017udf} and $11.9$--$60.0$ MeV in Ref.~\cite{Chen:2017vai} for $0.9<\Lambda<1.0$~GeV, a factor of five to twenty across a change of $0.1$~GeV in the cutoff. In contrast, in the present quark-model investigation, all the parameters of the quark-quark interaction are fixed beforehand, from the baryon spectrum, the deuteron binding energy, the $NN$ and $YN$ scattering data, and the charmed-baryon masses. None of them is adjusted to the $\Lambda_c\bar{N}$ system. The $\sigma$ meson mass, in particular, is fixed by the deuteron binding energy rather than chosen, and the cutoff is the one used in these earlier studies. Therefore, the binding energies reported here are predictions rather than fits. Even if the cutoff $\Lambda$ is released and varied with the coupling constants kept unchanged, the binding energies change only weakly, because the binding energy is defined as the difference between the calculated system energy and the calculated hadron-hadron threshold, and the two quantities shift together as $\Lambda$ varies.
	
Since $\Lambda_c$ and $\bar{N}$ contain no identical fermions, the quark-exchange effect that dominates the short-range behaviour of baryon-baryon systems plays no role here. The descriptions on the hadron level and the quark level are not expected to differ qualitatively, and the conclusions are broadly consistent. The binding energies themselves, however, are not directly comparable, because the cutoff masses and the scalar couplings are determined in very different ways. For the $\Lambda_cN$ case, both hadron-level and quark-level studies start from the same interactions and parameters as in the $\Lambda_c\bar{N}$ case. However, additional considerations are needed to include the quark-exchange effect between $\Lambda_c$ and $N$ in the hadron-level study~\cite{Maeda:2015hxa}. In the quark-level RGM study, the antisymmetrization between the clusters is naturally included. This well-defined origin leads to the very different behaviour of the $\Lambda_c\bar{N}$ and $\Lambda_c N$ systems. It is this comparison, rather than the reproduction of the hadron-level numbers, that the present calculation is intended to provide.

The absolute masses of the $\Lambda_c\bar{N}$ bound states found in Sec.~\ref{secIII}, $3080$--$3188$ MeV, lie in the region where quark-model calculations place the $3^1S_0$, $3^3S_1$, and $2^3D_1$ excitations of $c\bar{n}$ mesons~\cite{DiPierro:2001dwf,Li:2010vx,Song:2015fha,Ni:2021pce}. A $\Lambda_c\bar{N}$ bound state would therefore resemble an excited $D$ or $D^*$ meson, and if single-charm $J^P=0^-$ or $1^-$ signals are observed in this mass region in future experiments, additional information, such as their widths and decay branching fractions, should be considered to distinguish among conventional $c\bar{q}$ mesons, baryonium states, mixtures of the two, and other possible structures.

The binding energies quoted above were obtained from the generalized eigenvalue equation~\eqref{eigeneq} and rest on several approximations, of which the most consequential is the common oscillator frequency adopted for all the baryons. Following most quark-level RGM studies of hadronic molecules~\cite{Dai:2003dz,Huang:2004sj,Huang:2004ke,Huang:2005hy,Huang:2005cj,Huang:2005jf,Huang:2005gw,Wang:2011rga}, we keep a single value of $\omega$, with the Gaussian width parameter $b_n=1/\sqrt{m_n\omega}$ set to $0.5$ fm in the chiral SU(3) quark model and $0.45$ fm in the extended models. This approximation simplifies the evaluation of the kernels considerably, but, as discussed in Refs.~\cite{Huang:2018rpb,Song:2026zmm}, it is not fully consistent: once the quark-quark interaction is fixed, the wave function of each single baryon should minimize its own Hamiltonian, and since the constituents of different baryons feel different interactions, the frequencies they require are generally different. 

In Ref.~\cite{Huang:2018rpb}, the $NN$ interaction was revisited in the chiral SU(3) quark model by implementing the self-consistency requirement that the single-baryon wave functions minimize the Hamiltonian. In Ref.~\cite{Song:2026zmm}, a new RGM formalism for two-baryon systems with unequal oscillator frequencies was developed and applied to the $N\Delta$ system. It was shown that, once the frequency of each baryon is determined by minimizing its own mass, the adiabatic potentials change appreciably. In particular, the confinement potential, which gives no contribution between two color-singlet clusters under the common-frequency assumption, acquires a sizeable short-range contribution, and the $N\Delta$ phase shifts of most partial waves are significantly modified. The qualitative conclusion nevertheless survives, since no bound $N\Delta$ state is found in either treatment. An estimate of the effect of the numerical baryon sizes is provided by a recent study of singly bottomed dibaryons~\cite{Du:2026bot}, in which the results obtained with a single size parameter were compared with those obtained with an averaged value of the size parameters variationally determined for the two involved baryons. It was shown that the binding energies are shifted by $10$--$20$ MeV, without altering which states are bound; for the $\Delta\Sigma_b$ system with $I=1/2$ and $J=0$, for instance, the binding energy changes from $32.93$ to $14.56$ MeV. 

For the present calculation, this comparison suggests that the binding energies of the $\Lambda_c\bar{N}$ states, which range from $38$ to $145$ MeV, would be modified appreciably if hadron-dependent frequencies were employed, but that the states themselves are unlikely to disappear. The $\Lambda_cN$ states are a different matter. The conclusion that they are unbound should be regarded as indicative rather than quantitative. A calculation with hadron-dependent oscillator frequencies along the lines of Ref.~\cite{Song:2026zmm} is desirable; it has so far been carried out only for the $N\Delta$ system and is left for future work.

To summarize, we have investigated the $S$-wave $\Lambda_c\bar{N}$ bound-state problem within the chiral SU(3) quark model and its extended version by solving the RGM equation. The $^1S_0$ and $^3S_1$ states are degenerate within the framework adopted here. Three models are considered. Model I excludes vector-meson exchange, whereas Models II and III include it, with the vector coupling constant $g_{\mathrm{chv}}$ and the ratio of tensor to vector coupling $f_{\mathrm{chv}}/g_{\mathrm{chv}}$ set to $(2.351,0)$ and $(1.973,2/3)$, respectively. Bound $\Lambda_c\bar{N}$ states are obtained in all these models. Model II yields the deepest bound states, with binding energies ranging from $140.2$ to $145.2$ MeV, whereas Model I yields the shallowest bound states, with binding energies ranging from $37.9$ to $40.8$ MeV. The binding energies in Model III range from $111.7$ to $116.4$ MeV. The binding is driven primarily by the strongly attractive contributions from $\sigma$, $\epsilon$, and $\omega$ exchanges. For comparison, we also investigate the corresponding $S$-wave $\Lambda_cN$ dibaryon states and find no bound-state solutions. We hope the present work can be helpful for future experimental search of the baryonium states at facilities such as LHCb and Belle II. 
    
\begin{acknowledgments}
We thank Prof. Wei Shan for helpful discussions. This work is supported by the National Natural Science Foundation of China under Grants Nos. 12575093, 12475143, 12235008, and 12175240, and by the Shandong Provincial Natural Science Foundation (ZR2023MA041).
\end{acknowledgments}

\bibliographystyle{apsrev4-1}
\bibliography{refs}

\end{document}